\documentclass[sigconf]{aamas}

\usepackage{balance}
\usepackage{amsmath}
\newif\ifarxiv\arxivtrue
\newif\ifsupp
\newcommand{\ext}{\ifarxiv\else\ of the extended version~\cite{wang2027extended}\fi}
\newcommand{\mainobj}[3]{\ifarxiv#1~\ref{#2}\else#1~#3 of the main text\fi}
\newcommand{\maineq}[2]{\ifarxiv Equation~(\ref{#1})\else Equation~(#2) of the main text\fi}

\newif\ifextended
\ifarxiv\extendedtrue\fi
\ifsupp\extendedtrue\fi
\ifextended
  \usepackage{placeins}
\fi
\makeatletter
\newcommand{\balancelastrefpage}{%
  \let\cf@bibitem\bibitem
  \def\bibitem{\ifnum\value{page}=\getpagerefnumber{bib:end}\relax\balance\fi\cf@bibitem}}
\makeatother

\title[Multi-Agent Structure Adds Little over Majority Voting]{Once the Model Reasons, Multi-Agent Structure \texorpdfstring{\\}{}Adds Little over Majority Voting}

\ifdefined\submissionType
\submissionType{Research Paper Track}
\doi{}

\makeatletter
\gdef\@copyrightpermission{
  \begin{minipage}{0.2\columnwidth}
   \href{https://creativecommons.org/licenses/by/4.0/}{\includegraphics[width=0.90\textwidth]{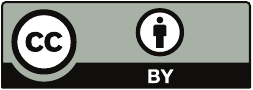}}
  \end{minipage}\hfill
  \begin{minipage}{0.8\columnwidth}
   \href{https://creativecommons.org/licenses/by/4.0/}{This work is licensed under a Creative Commons Attribution International 4.0 License.}
  \end{minipage}
  \vspace{5pt}
}
\makeatother
\setcopyright{ifaamas}
\acmConference[AAMAS 2027]{Proceedings of the 26th International Conference on Autonomous Agents and Multiagent Systems (AAMAS 2027)}{3--7 May 2027}{Hanoi, Vietnam}{M.~Baldoni, F.~Fang, W.~Yeoh, N.~Yorke-Smith (eds.)}
\copyrightyear{2027}
\acmYear{2027}
\acmDOI{}
\acmISBN{}
\acmSubmissionID{3014}
\fi

\newcommand{\E}{\mathbb{E}}
\newcommand{\Var}{\operatorname{Var}}
\newcommand{\Cov}{\operatorname{Cov}}
\newcommand{\pbar}{\bar p}
\newcommand{\Pol}{\Pi}
\newcommand{\keff}{k_{\mathrm{eff}}}
\newcommand{\Acc}{\mathrm{Acc}}
\newcommand{\MV}{\mathrm{MV}}
\newcommand{\anc}{\operatorname{anc}}
\newcommand{\indeg}{\operatorname{indeg}}
\newcommand{\ind}[1]{\mathbf{1}[#1]}
\newcommand{\varhat}[2]{\widehat{\mathrm{var}}_{#1}^{\mathrm{#2}}}
\newcommand{\lvl}[1]{\ifmmode\text{\upshape L#1}\else L#1\fi}

\titlenote{Extended version of the paper accepted for the Proceedings of the 26th International Conference on Autonomous Agents and Multiagent Systems (AAMAS 2027), with Appendices A to E.}

\author{Shi Wang}
\authornote{Both authors contributed equally to this work.}
\affiliation{%
  \institution{University of Pennsylvania}
  \city{Philadelphia}
  \country{United States}}
\email{stevew29@sas.upenn.edu}

\author{Chuyue Wang}
\authornotemark[2] %
\affiliation{%
  \institution{University of Pennsylvania}
  \city{Philadelphia}
  \country{United States}}
\email{wangcy07@sas.upenn.edu}

\begin{abstract}
When several calls to one language model answer the same question, how much does coordination add over majority voting? Many comparisons change the model, the agents and the budget together. We vary the reasoning effort of gpt-5-nano from minimal to high and compare aggregation, role prompts and graph selection with voting at the same number of calls. We show how \emph{within-question randomness}, the variance in correctness across repeated answers to one question, bounds the gain from selecting among independent samples. The reason this gain shrinks depends on the task. As effort rises, competition mathematics questions become more consistently solved or missed, while Codeforces accuracy approaches its ceiling. On multi-hop question answering, calls already agree on correctness at minimal effort. There, homogeneous solvers and an aggregator beat voting by 9.2 percentage points at 2.5 times the cost, and changing the prompt alone also helps a single call. From medium effort on, no tested structure reliably beats voting on mathematics or question answering. On code at high effort, the best role set leads by 4.5 points (95\% interval -0.1 to 9.1) and homogeneous solvers by 4.1. We find no reliable advantage from role specialization when pooling chains and stars. We use single-agent agreement to allocate a pilot targeting 32 pairs of questions and graph sizes. Across 90 settings the pilot agrees with the full experiment in 90\% of trials and detects 72\% of gains of at least 3 points, with 8\% false alarms. These results concern agents that share a model, question and objective.
\end{abstract}


\begin{document}
\maketitle

\section{Introduction}\label{sec:intro}

Automatic multi-agent design assumes that structure adds accuracy. Wired into the right communication graph and given the right role prompts, a group of LLM nodes is expected to answer questions that one call to the same model cannot. Designers search over communication graphs~\cite{zhang2024gdesigner}, workflows and architectures~\cite{zhang2024aflow,zhang2025maas}, and prompts together with topologies~\cite{zhou2025mass}. These gains were measured with the worker's reasoning held at one setting. Reasoning models now expose an \emph{effort} control that lets one model think briefly or at length, so the premise needs a test along the axis that has changed. Provider guidance recommends higher effort for harder reasoning tasks~\cite{openai2026latest,openai2026reasoning}. In multi-turn agents higher effort can lower the cost of a task. Switching thinking on can cut the turns and tool calls of planning agents~\cite{zhang2026deepplanning} and the turns of coding and data agents~\cite{yuan2026workload}, and differences in thinking tokens and turns can outweigh the listed price~\cite{chen2026pricereversal}. On single calls it raises the cost, from 1.2 to 18.4 thousand tokens per mathematics question between minimal and high effort of gpt-5-nano, so we price every rung per question. Does coordination still help when each call can reason at length?

\begin{figure*}[t]
\centering
\includegraphics[width=\textwidth]{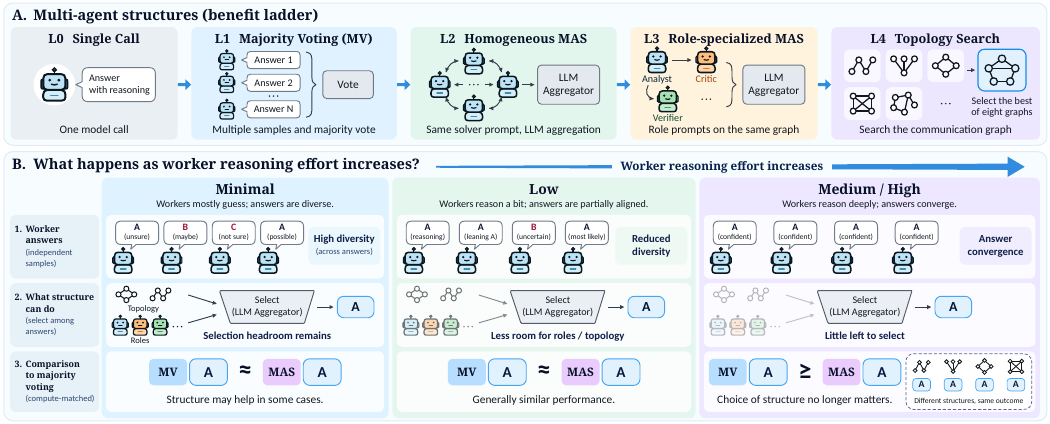}
\caption{\textbf{Benefit ladder and the effect of reasoning effort.} Panel A: rungs \lvl{0}--\lvl{4}, each priced against \lvl{1}. Panel B: converging answers, shrinking headroom for roles and topology.}
\Description{Two vertically stacked panels. Panel A shows five multi-agent architecture stages from left to right, using robot illustrations, voting, LLM aggregators, role labels and communication graphs. Panel B has columns for minimal, low, and medium or high worker reasoning effort, and rows for worker answers, what structure can select, and comparison to compute-matched majority voting. Diverse answer letters at minimal effort become the same answer at medium or high effort, with less scope for roles or topology to change the outcome.}
\label{fig:ladder}
\end{figure*}

Recent comparisons find that the advantage of multi-agent systems (MAS) over a single agent narrows as the backbone grows stronger~\cite{gao2025sasmas,kim2025scaling,yang2025mad} and brings limited and inconsistent gains once thinking is switched on~\cite{li2026comprehensive}. Automatically generated MAS lose to chain-of-thought majority voting~\cite{jwalapuram2026illusion}, and single agents match or outperform MAS under equal thinking-token budgets~\cite{tran2026equal}. These studies vary the model, the framework or the budget, often several at once. They leave open which part of a MAS stops paying as the worker improves, and why.

We hold everything fixed except the worker's reasoning effort: one model at four effort levels, one role library, one node set and one set of questions. A MAS is here a set of calls to this model, each under its own role prompt, that work on one shared question and exchange messages along a communication graph. On this fixed stage we price each layer of structure with a \emph{benefit ladder} (Figure~\ref{fig:ladder}). Rung \lvl{0} is a single call. \lvl{1} adds samples, as majority voting over independent chain-of-thought calls, one per node of the MAS~\cite{wang2022selfconsistency}. \lvl{2} adds LLM aggregation of homogeneous solvers. \lvl{3} uses the default role set, and \lvl{4} adds topology as the best of eight graphs chosen by cross-validation. Every rung is priced against \lvl{1}. For the two levers that automatic design searches over, role prompts and topology, we also ask whether \emph{any} choice in the search space helps. We estimate the true variance between structures, net of resampling noise, over 634 role-labeled graphs and 188 role sets.

Our thesis is that every rung feeds on the randomness of the worker's answers within a question, $\Pol(e)=\E_q[p_q(1-p_q)]$. While a question's success probability $p_q$ sits between 0 and 1, independent samples complement each other and selecting among them pays. Role prompts then push samples toward different answers, and the topology decides how many independent answers reach the LLM Aggregator. The effect of effort on this randomness depends on the task. It can turn within-question randomness into between-question difficulty, so that questions are reliably solved or reliably failed and independent agents err together. It can raise accuracy toward its ceiling, leaving little randomness to share even when error correlation stays stable. Or the task can be polarized for the model at the lowest effort already. Section~\ref{sec:theory} turns this account into four propositions and a decomposition of $\Pol$ that sorts tasks into these three regimes. We study one task in each: mathematics polarizes, code reaches its ceiling, and multi-hop question answering is polarized from the start (Section~\ref{sec:res-regimes}).

At minimal effort, homogeneous solvers and an LLM Aggregator beat voting by 9.2 points on question answering. A single call under the Aggregator's prompt also gains 9.6 points over the single-agent prompt. The two comparisons have different baselines, but the second shows that a large gain is possible without communication. On mathematics the homogeneous star gains 3.0 points over voting. Averaging the star and chain gives $-0.1$.
From medium effort on, no rung reliably beats voting on mathematics or question answering. On code at high effort the cross-validated role set is 4.5 points ahead (95\% interval $-0.1$ to $+9.1$), close to the homogeneous system's $+4.1$. When we match nodes, calls and answering sources, role-specialized and homogeneous stars differ by $-1.6$ to $+0.9$ points on mathematics and question answering. On \mbox{gpt-oss-20b}, a second reasoning model, no rung reliably beats voting on any task.
The compute rung shrinks as well. On mathematics, majority voting adds 8.1 points at minimal effort and 0.4 at high effort, and at matched cost two medium-effort samples beat eight low-effort ones (76.0\% against 74.1\%).

Before searching for a graph or role set, a designer can estimate $\Pol(e)$ and pass@$n$ from single-agent samples. The first predicts what voting buys over one call. The second bounds what any selector of those $n$ samples can achieve. On mathematics at medium effort the gap between voting and this oracle is 3.8 points. How much of that gap a structure can close still needs a direct comparison (Section~\ref{sec:res-mech}). We use the samples to allocate a pilot across questions and graph sizes. At a target of 32 pairs the pilot detects 72\% of the gains of at least 3 points, with 8\% false alarms (Section~\ref{sec:transfer}).

This paper makes four contributions.
\begin{itemize}
\item We vary only the reasoning effort within one model and break the benefit of a MAS into a ladder of compute, LLM aggregation, role prompts and topology, each rung priced against compute-matched majority voting. For role prompts and topology, the levers that automatic design searches, a variance decomposition tests whether a better role set or graph exists among those sampled (Section~\ref{sec:setup}).
\item We prove that the within-question randomness $\Pol$ bounds the gain from selecting among sampled answers, fixes the error correlation between independent calls and limits what topology can change, and that role prompts change accuracy only as far as they move the answer distribution. A decomposition of $\Pol$ sorts tasks into three regimes, polarizing, ceiling and pre-polarized (Section~\ref{sec:theory}).
\item Across 42 groups of mathematics, programming and multi-hop questions, we identify where aggregation improves on voting and test whether role prompts or topology account for the gains. We compare four effort levels of gpt-5-nano and check the pattern on three other models (Sections~\ref{sec:res-ladder} to~\ref{sec:res-mech}).
\item We estimate a structure's gain and the risk of a wrong decision from a pilot stratified by single-agent agreement. We test the estimates on held-out pairs, repeated executions and 30 later settings (Section~\ref{sec:transfer}).
\end{itemize}

\section{Related Work}\label{sec:related}

The advantage of multi-agent systems over a single agent shrinks as the worker improves. Gao et al.~\cite{gao2025sasmas} report that it narrows from about 9--16 points to 0.8--3 points as the backbone moves to stronger models, while the MAS consume 4--220$\times$ more prefill tokens. Across 260 configurations of agent systems, Kim et al.~\cite{kim2025scaling} find that coordination yields diminishing returns once the single agent passes a performance threshold. On mathematics, debate offers limited advantages over single-agent test-time scaling at matched generations, more on harder problems and weaker models, and little from agent diversity~\cite{yang2025mad}. With thinking switched on, extra multi-agent interaction brings limited and inconsistent gains~\cite{li2026comprehensive}. Only this last study holds the weights fixed, and it switches thinking on or off without matching compute. None of these studies separates roles from topology, and none measures why the advantage shrinks as one model reasons more (Table~\ref{tab:related}).

Matched on compute, sampling and voting are hard to beat. Majority voting over chain-of-thought samples~\cite{wang2022selfconsistency} and sampling-and-voting~\cite{li2024moreagents} are strong baselines, and coverage grows with the number of samples~\cite{brown2024monkeys}. A vote's accuracy can rise and then fall with the number of calls, because extra calls help easy questions and hurt hard ones~\cite{chen2024morecalls}. Choi et al.~\cite{choi2025debate} show that majority voting accounts for most of the gain attributed to multi-agent debate~\cite{du2023debate}, and that debate alone is a martingale over beliefs that does not raise expected correctness. Automatically generated MAS underperform chain-of-thought majority voting while costing up to 10$\times$ more~\cite{jwalapuram2026illusion}, and single agents match or outperform MAS on multi-hop reasoning under equal thinking-token budgets, which Tran and Kiela explain with the data processing inequality~\cite{tran2026equal}. Independent sampling beats agentic reasoning on Codeforces in accuracy per dollar and per call~\cite{dong2026sampling}. At a fixed number of model calls, an evolved Planner--Executor--Critic team does not beat a single evolved agent, and its planner and critic prompts evolve to empty text~\cite{dylan2026equal}. We adopt compute-matched majority voting as the reference rung and add the effort axis.

Diversity is what an ensemble needs, and strong models erode it. Yang et al.~\cite{yang2026diversity} show that the uncertainty of the task bounds MAS performance, that gains depend on the number of effective channels the system accesses, and that homogeneous agents saturate early because their outputs are correlated. Heterogeneity in models, prompts or tools keeps paying, with two diverse agents matching or exceeding sixteen homogeneous ones. Larger and more accurate models make highly correlated errors~\cite{kim2025correlated}. Ensemble theory prices such correlation through the ambiguity and bias--variance--covariance decompositions~\cite{krogh1995ensembles,ueda1996generalization,brown2005diversity,wood2023unified}, and diverse groups of problem solvers can outperform high-ability ones~\cite{hong2004diverse}. Reasoning models simulate multi-agent-like interactions inside one trace~\cite{kim2026societies}. We measure the correlation, the effective channels and the diversity that roles add within one model as its effort rises, and show that for conditionally independent agents correlation and polarization are one quantity (Proposition~\ref{prop:p2}).

Some studies report gains from structure. A brain-inspired graph MAS improves both standard and reasoning models on Game24, Six Fives and Tower of London over ReAct and Tree-of-Thoughts baselines~\cite{hao2026bigmas}. In an agentic-web benchmark, multi-agent coordination generally lags behind centralized retrieval, but it can lead on question answering, the gap shrinks with model scale, and thinking improves both interaction reliability and task performance~\cite{zhong2026agentwebbench}. At comparable compute, debate and mixture-of-agents beat majority voting by 1.3 and 2.7 points on MMLU-Pro with a 4-bit Llama 3.1 70B~\cite{wunderlich2026pareto}. Topology-aware orchestration gains 12--23\% relative to a single model on SWE-bench, GPQA and retrieval-augmented tasks, but 2.8--4.5 points over the best static topology and about one point over compute-matched majority voting~\cite{yu2026adaptorch}.\looseness=-1

Automatic designers search the two levers we decompose. G-Designer decodes a task-adaptive topology with a graph auto-encoder~\cite{zhang2024gdesigner}, AFlow searches code-represented workflows with Monte Carlo tree search~\cite{zhang2024aflow}, MaAS samples query-dependent architectures from an agentic supernet~\cite{zhang2025maas}, and MASS optimizes prompts and topologies in interleaved stages~\cite{zhou2025mass}. Budget-aware methods choose a backbone for each agent and then a topology~\cite{yang2025bamas,cai2025agentbalance}, and Ares sets a reasoning effort for each step of one agent~\cite{yang2026ares}. We test whether the search space holds a gain at the effort levels at which such methods run (Section~\ref{sec:res-levers}).

Collective-intelligence theory supplies the rest of our model. Condorcet's jury theorem~\cite{condorcet1785essai} and its correlated-vote extension~\cite{ladha1992condorcet} govern the voting rungs. DeGroot updating~\cite{degroot1974consensus} and informational cascades~\cite{bhw1992cascades} govern how a node weighs its own derivation against upstream messages. Surowiecki's conditions of diversity, independence, decentralization and aggregation~\cite{surowiecki2004wisdom} name what reasoning erodes. Reinforcement learning with verifiable rewards raises single-sample accuracy without eliciting reasoning patterns beyond those of the base model~\cite{yue2025rlvr}, which motivates our assumption that reasoning concentrates the answers under different role prompts on a common one.

\begin{table}[t]
\caption{\textbf{Only this study meets all five criteria.}}
\label{tab:related}
\small
\setlength{\tabcolsep}{2pt}
\begin{tabular*}{\columnwidth}{@{\extracolsep{\fill}}lccccc@{}}\toprule
Study & Effort & Roles & Topology & Matched & Mechanism \\ \midrule
\cite{gao2025sasmas} & No & No & No & No & No \\
\cite{kim2025scaling} & No & No & Partial & Yes & Yes \\
\cite{li2026comprehensive} & On/off & No & Partial & No & No \\
\cite{yang2025mad} & No & Mixed & No & Yes & No \\
\cite{tran2026equal} & Tokens & No & Partial & Yes & Partial \\
\cite{jwalapuram2026illusion} & No & No & Partial & No & Partial \\
\cite{dong2026sampling} & No & No & No & Yes & Partial \\
\cite{dylan2026equal} & No & Yes & No & Yes & Partial \\
\cite{yang2026diversity} & No & Mixed & No & No & Yes \\
\addlinespace[3pt]
\textbf{This work} & Yes & Yes & Yes & Yes & Yes \\ \bottomrule
\end{tabular*}
\par\smallskip
\footnotesize
\raggedright
\emph{Effort.} Studies vary reasoning at fixed weights via a switch (On/off), a thinking token budget (Tokens) or an effort setting (Yes).\par
\emph{Roles.} Only role prompts vary. The graph and call count stay fixed. Mixed indicates a comparison of heterogeneous agents.\par
\emph{Topology.} The study measures variance across graphs. Partial indicates a comparison of a few architectures.\par
\emph{Matched.} The baseline matches the call count, token count or cost.\par
\emph{Mechanism.} The study measures the proposed driver of the gain and tests its prediction on the same runs. Partial indicates an explanation without that test.
\end{table}

\section{Theoretical Analysis}\label{sec:theory}
We study one model with fixed weights at ordered reasoning-effort levels
$e\in\{\text{minimal}<\text{low}<\text{medium}<\text{high}\}$ and ask how
the gain of each rung of the ladder (\lvl{0}--\lvl{4},
Section~\ref{sec:intro}) changes with $e$; each of \lvl{1}--\lvl{4} makes
$n$ calls per question. On question $q$, a baseline call at level $e$
succeeds with probability $p_q=p_q(e)$, and $\mathbb E[\cdot]$ and
$\operatorname{Var}_q$ are taken over questions. Write $\bar p=\mathbb E[p_q]$
for single-call accuracy; $\Pi=\mathbb E[p_q(1-p_q)]$ for the
within-question randomness, the mean resampling variance of one question,
which is small when each $p_q$ is near 0 or 1; and
$H_k=\mathbb E[1-(1-p_q)^k-p_q]$ for the headroom of $k$ samples, pass@$k$
(the probability that some of $k$ samples is correct) minus pass@1.
Independent calls are conditionally independent given $q$. The
total-variance identity
\begin{equation}\label{eq:ltv}
 \bar p(1-\bar p)=\Pi+\operatorname{Var}_q(p_q)
\end{equation}
splits the spread of outcomes into a within-question part $\Pi$ and a
between-question part $\operatorname{Var}_q(p_q)$. With $\rho$ the share of
the between-question part, which Proposition~\ref{prop:p2} identifies as the
error correlation between independent calls,
\begin{equation}\label{eq:pidecomp}
 \Pi=(1-\rho)\,\bar p(1-\bar p),\qquad
 \Delta\ln\Pi=\underbrace{\Delta\ln(1-\rho)}_{\text{polarization}}
 +\underbrace{\Delta\ln[\bar p(1-\bar p)]}_{\text{ceiling}}
\end{equation}
when both values of $\Pi$ are positive. For the role layer we assume \emph{common-mode concentration}, under
which the relevant prompts concentrate on a common question-dependent
answer with off-mode mass at most $\epsilon_q(e)$. Every bound below is
non-decreasing in $\Pi(e)$ and $\mathbb E[\epsilon_q(e)]$ and holds at each
$e$, so it moves with effort exactly as far as these quantities do, which
Section~\ref{sec:res-regimes} measures for each task. A node that receives
upstream answers can select one of them, re-derive the answer independently,
or derive it from upstream content. The propositions bound the first two by
$\Pi$. The third can exceed the bound, and Section~\ref{sec:res-mech}
measures how often it occurs. Proofs and further bounds are in~Appendix~A\ext.

\begin{proposition}[Selection]\label{prop:p1}
For $k$ conditionally iid baseline answers and an aggregator that can be
correct only if some candidate is correct, with $\operatorname{Acc}$ the
accuracy of its output,
\begin{equation}
 \operatorname{Acc}-\bar p\le H_k\le(k-1)\Pi,
\end{equation}
and an idealized selector attains the first bound. The bound covers
aggregators that select among candidates, including answer-class
plurality.
\emph{Prediction (Appendix~C): selection gains stay below $H_k$
and are small wherever $\Pi$ is.}
\end{proposition}

\begin{proposition}[Correlation]\label{prop:p2}
For two conditionally iid sources with $0<\bar p<1$, the correlation
$\rho$ of their correctness across questions is
$\rho=1-\Pi/[\bar p(1-\bar p)]$, and they disagree on correctness with
probability $2\Pi$. For $k$ exchangeable sources with $\rho\ge0$, the variance of their
vote fraction equals that of $k_{\rm eff}=k/[1+(k-1)\rho]$ independent
sources, with $1\le k_{\rm eff}\le k$. Question difficulty is the common
cause of the correlation, since both sources tend to succeed on easy
questions and to fail on hard ones. Hence $\rho$ rises with $e$ exactly when the
polarization term of Equation~\eqref{eq:pidecomp} acts; when $\Pi$ falls
only through the ceiling term, $\rho$ and $k_{\rm eff}$ stay where they were.
\emph{Prediction (Figure~\ref{fig:regimes}): half the
disagreement rate of two sources matches $\Pi$, and the source correlation
follows the single-agent $\rho$ of each task.}
\end{proposition}

Equation~\eqref{eq:pidecomp} and Proposition~\ref{prop:p2} sort tasks into
three regimes. In a \emph{polarizing} task, $\rho$ rises and $\Pi$ falls
faster than rising accuracy alone explains; the headroom closes and the
sources become redundant. In a \emph{ceiling} task, $\rho$ stays flat and
$\Pi$ falls only because accuracy rises; the headroom closes while the
source correlation stays constant. In a \emph{pre-polarized} task, $\rho$ is high
and $\Pi$ small at the lowest effort, and effort moves questions from
reliably failed to reliably solved; the headroom is small at every level.
All three regimes predict that selection gains are bounded by $\Pi$; they differ in why the bound is small.\looseness=-1

A graph chains several aggregation steps, and its topology decides which
candidates reach the final answer.

\begin{proposition}[Topology envelope]\label{prop:p3}
Suppose the final answer selects from a pool of conditionally iid
baseline derivations. Let $m(G)$ bound the pool size before any selection
in graph $G$ and let $m_{\max}=\max_G m(G)\le n$. If every
graph is no-harm, that is, at least as accurate as one call with
$\operatorname{Acc}(G)\ge\bar p$, then the standard deviation of accuracy
across graphs satisfies
\begin{equation}
 \operatorname{SD}_G\le H_{m_{\max}}/2\le(m_{\max}-1)\Pi/2 .
\end{equation}
Without no-harm, candidate membership alone gives
$\operatorname{SD}_G\le M\Pi/2$ for a pool of $M$ candidates.
If the LLM Aggregator $F$ re-derives with probability $w_F$, its self-weight, and otherwise
copies an input, and ignores upstream content when it re-derives, every
graph's accuracy lies within $1-w_F$ of $F$'s standalone accuracy. An $F$
that re-derives \emph{from} upstream content, such as facts extracted by
other nodes, can exceed the selection headroom.
\emph{Prediction (Appendix~C): the between-graph SD stays below
$(m_{\max}-1)\Pi/2$.}
\end{proposition}

\begin{proposition}[Role invariance]\label{prop:p4}
Let $\pi_r$ be the answer distribution under role prompt $r$, $r_i$ the
role of sample $i$ and $r_0$ the homogeneous baseline role. For independent
role-conditioned samples passed to the same aggregation rule, replacing
every role by $r_0$ changes accuracy by at most
$\sum_i\mathbb E[\operatorname{TV}(\pi_{r_i},\pi_{r_0})]$, where
$\operatorname{TV}$ is total-variation distance; under common-mode
concentration this is at most $n\,\mathbb E[\epsilon_q]$. The disagreement
surplus $S_{rs}$, the probability that answers under roles $r$ and $s$
differ minus the mean probability that two answers under one role differ,
satisfies
\begin{equation}\label{eq:surplus}
 S_{rs}=\tfrac12\mathbb E[\|\pi_r-\pi_s\|_2^2]\le\mathbb E[\epsilon_q^2],
\end{equation}
with $\|\cdot\|_2$ the Euclidean norm over answers. Within-role resampling
noise cancels in $S_{rs}$, which therefore measures only how far roles
move the answer distribution. Both bounds constrain role effects of either
sign.
\emph{Prediction (Appendix~C): the surplus and the magnitude of
role effects shrink as rising effort concentrates the role prompts on a
common answer.}
\end{proposition}

Together the propositions cap every rung. If each final answer selects
among candidates from a pool of at most $M\ge n$ conditionally iid baseline
derivations and complete messages are conditionally invariant to roles, the
rung gains at most $(M-1)\Pi+n\,\mathbb E[\epsilon_q]$ over one call
(Appendix~A).
Every selection-type layer of structure is thus worth at most what the
task's within-question randomness leaves at that effort level.

\section{Experiments}\label{sec:setup}\label{sec:results}

\textit{Tasks and models.}\ We use three task families: competition mathematics (M; MATH~\cite{hendrycks2021math} level 5 and Omni-MATH~\cite{gao2025omnimath}, 18 groups), Codeforces programming~\cite{penedo2025codeforces} (C; ratings 800--2199, 16 groups) and multi-hop question answering (Q; HotpotQA~\cite{yang2018hotpotqa} and MuSiQue~\cite{trivedi2022musique}, 8 groups). Each of 21 contexts (source and difficulty band) supplies the same questions at two graph sizes $n\in\{4,7\}$. This gives 42 groups and 670 distinct questions, 32 per context except for 30 in one Omni-MATH context. We grade by symbolic equivalence, hidden tests or exact match. Truncated answers count as wrong. The main worker is gpt-5-nano~\cite{openai2025gpt5} at its four effort levels, minimal, low, medium and high.

\textit{Structures and the ladder.}\ Every MAS takes its nodes from one library of 14 role prompts and ends at an LLM Aggregator $F$; each node sees the question and the answers of its in-neighbors. A node that answers the question without upstream input is an \emph{answering source}. \lvl{0} is one call under a single-agent prompt, which differs from the library's node prompts, and \lvl{1} is majority voting over $k=n$ such calls~\cite{wang2022selfconsistency}, on code a plurality over the programs' outputs on the public examples. \lvl{2} averages homogeneous solvers on a chain and a star. \lvl{3} averages the default roles on a chain and a parallel graph. \lvl{3$'$} selects among five role sets on each of the two fixed shapes, and \lvl{4} among eight graphs with fixed roles, both by cross-validation. Each configuration on rungs \lvl{1} to \lvl{4} makes $n$ calls. Comparisons pair the same question and size. Each of the 42 groups draws its own role sets and graphs, so the two levers run 634 distinct role-labeled DAGs, over 94 topologies and 188 role sets.

\textit{Analysis.}\ For the topology and role levers we split outcome variance into true between-structure variance, structure$\times$question interaction and resampling noise, using repeated cells, and report the between-structure SD net of noise with a permutation test and the cross-validated best against the default. We bootstrap question and size pairs and check clustering by question. Six tests, Holm-corrected, check on M and C that \lvl{3} is not superior to \lvl{1} at medium effort ($\lvl{3}-\lvl{1}<+3$ points) and that the role contrast and the between-graph variance shrink from minimal to medium effort. The role hypothesis of Proposition~\ref{prop:p4} predicts that the contrast vanishes whatever its sign, so we add a sign-free version outside the family. The full design, cost and statistical model are in Appendix~B, and the repository~\cite{wang2027archive} provides the prompts, run records and analysis scripts.

\textit{Other models.}\ gpt-oss-20b~\cite{openai2025gptoss}, gpt-6-luna and gpt-4.1-nano run a reduced design and repeat the pattern (Table~\ref{tab:ladder}; Appendix~C).
On gpt-oss-20b, a second reasoning model, no rung reliably beats majority voting at any effort level on any task, and the non-superiority test holds at medium effort (Holm $p=0.003$ on mathematics and on code).
gpt-6-luna gains up to 9.8 points from structure with reasoning off, on mathematics, at most 4.2 with low effort, on code, and none on question answering. gpt-4.1-nano, which does not reason, loses 4 to 7 points with every rung on mathematics and code and 1 to 4 on question answering.
The results below are those of gpt-5-nano.

\subsection{The Benefit Ladder and the Structural Levers}\label{sec:res-ladder}\label{sec:res-levers}

\begin{figure*}[t]
\centering
\includegraphics[width=\textwidth]{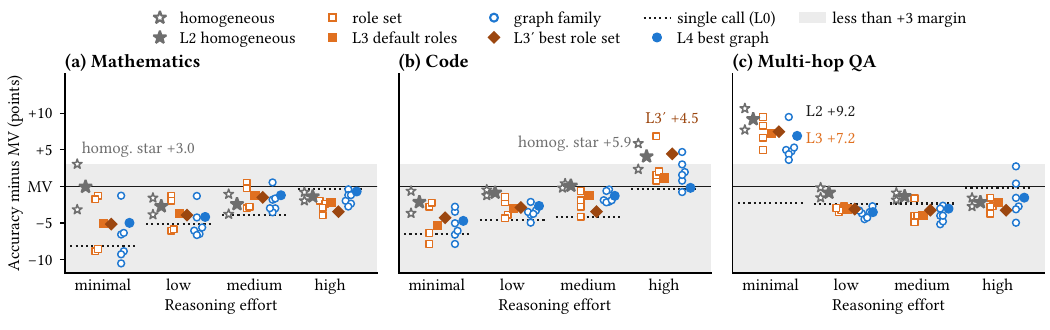}
\caption{\textbf{Structures minus majority voting (MV) at equal calls, paired by question.} Panels: mathematics, code, multi-hop QA. Open: structures; filled: rungs \lvl{2}--\lvl{4}; dotted: one call; gray: below the +3-point margin.}
\Description{Three panels (mathematics, code, multi-hop QA) plot each structure's accuracy minus majority voting against four effort levels. Multi-hop QA structures sit 4 to 11 points above majority voting at minimal effort. From low effort on, the rungs are at most 0.1 points above zero except for code at high effort, where the best role set is at +4.5, the homogeneous MAS at +4.1 and the default role set at +1.2.}
\label{fig:funnel}
\end{figure*}

At medium effort \lvl{3}$-$\lvl{1} is $-1.2$ points on mathematics and $-1.3$ on code (Figure~\ref{fig:funnel} and Table~\ref{tab:ladder}). The one-sided 95\% upper bounds are $-0.2$ and $+0.2$ points. Both rule out a gain of 3 points (Holm $p=0.003$). The homogeneous \lvl{2} scores $-2.4$ and $+0.1$ points relative to voting. Selecting the best of five role sets (\lvl{3$'$}) or eight graphs (\lvl{4}) on half the questions and scoring it on the other half leaves a deficit of 1.2 to 3.4 points on these tasks.
On multi-hop QA at medium effort, the workflow selected by AFlow~\cite{zhang2024aflow} differs from majority voting at equal calls by $-0.3$ points ($-2.7$ to $+2.0$), and that of a second search by $-0.8$ ($-3.8$ to $+2.2$; Appendix~C).
At high effort no rung reliably beats majority voting on mathematics or question answering. At matched cost structure also trails on mathematics, with four low-effort samples at $71.3\%$ against $68.4\%$ for the role-specialized MAS at the same \$0.0033 per question (Appendix~C). From low effort on the role-specialized MAS also uses fewer tokens than the vote on mathematics and code (Table~\ref{tab:ladder}).

Where structure does pay, it supplies what the single-call prompt or a weak vote leaves out. At minimal effort on question answering the homogeneous MAS adds $9.2$ points over majority voting ($4.6$ to $13.8$) at 2.5 times its cost. One call under the LLM Aggregator's prompt, with no upstream input, scores $9.6$ points above the single call ($4.5$ to $15.0$; Appendix~C). Changing the prompt alone thus produces a similar gain over a different baseline. From low effort on the prompt has no clear advantage. On mathematics only the homogeneous star gains ($+3.0$, $0.4$ to $5.7$), and on code no rung does. On code at high effort the cross-validated best role set is ahead by $4.5$ points ($-0.1$ to $+9.1$), and the non-superiority bound for \lvl{3} fails (upper bound $+4.7$ points, $p=0.19$). The homogeneous MAS is close ($+4.1$). Neither interval excludes zero. Majority voting adds $0.4$ points over one call in that setting, while an oracle choosing among the same samples would add $11.3$. Plurality over the outputs on the public examples leaves this headroom unused, and an LLM Aggregator can also read the programs.

\begin{table*}[t]
\caption{\textbf{Each rung against majority voting at equal calls, under the cap that the single-agent samples set.} Cap: pass@$n$ minus \lvl{1}, the most that selecting among $n$ single-agent answers can add. Points; tokens in thousands per question. Bold: 95\% interval excludes zero; $^\dagger$: above the cap in point estimate. Questions: all of them for gpt-5-nano up to medium effort, except \lvl{2} and \lvl{3$'$} at medium effort; the four-context subset for these and for all other columns.}
\label{tab:ladder}
\small
\setlength{\tabcolsep}{5.2pt}
\begin{tabular}{@{}llrrrrrrrrrr@{}}\toprule
 & & \multicolumn{4}{c}{gpt-5-nano} & \multicolumn{3}{c}{gpt-oss-20b} & \multicolumn{2}{c}{gpt-6-luna} & \multicolumn{1}{c}{4.1-nano} \\ \cmidrule(lr){3-6}\cmidrule(lr){7-9}\cmidrule(lr){10-11}\cmidrule(l){12-12}
Domain & Quantity & minimal & low & medium & high & low & medium & high & none & low & none \\ \midrule
Mathematics & cap: pass@$n-$\lvl{1} & 10.5 & 5.3 & 3.8 & 6.2 & 14.6 & 5.5 & 3.9 & 13.9 & 6.1 & 12.7 \\
 & \lvl{2}$-$\lvl{1} & $-0.1$ & $\mathbf{-2.7}$ & $\mathbf{-2.4}$ & $-1.4$ & $-2.7$ & $\mathbf{-4.7}$ & $-3.3$ & $\mathbf{+9.8}$ & $\mathbf{+2.4}$ & $\mathbf{-4.2}$ \\
 & \lvl{3}$-$\lvl{1} & $\mathbf{-5.0}$ & $\mathbf{-3.7}$ & $-1.2$ & $-2.1$ & $-2.7$ & $\mathbf{-7.3}$ & $-3.1$ & $+2.5$ & $+1.8$ & $\mathbf{-6.8}$ \\
 & \lvl{3$'$}$-$\lvl{1} & $\mathbf{-5.1}$ & $\mathbf{-3.9}$ & $-1.5$ & $-3.4$ & $\mathbf{-4.2}$ & $\mathbf{-6.1}$ & $\mathbf{-3.4}$ & $\mathbf{+4.2}$ & $-0.4$ & $\mathbf{-5.8}$ \\
 & \lvl{4}$-$\lvl{1} & $\mathbf{-5.0}$ & $\mathbf{-4.2}$ & $-1.2$ & $-0.7$ & $\mathbf{-4.8}$ & $\mathbf{-8.2}$ & $\mathbf{-4.4}$ & $\mathbf{+6.5}$ & $-0.3$ & $\mathbf{-6.4}$ \\
\addlinespace[2pt]
 & tokens, \lvl{1} & 6.4 & 11.9 & 46.8 & 82.0 & 10.1 & 34.0 & 110.2 & 2.9 & 6.2 & 13.2 \\
 & tokens, \lvl{3} & 7.9 & 10.7 & 35.9 & 60.8 & 8.4 & 19.8 & 68.2 & 5.4 & 6.2 & 12.6 \\
\addlinespace[4pt]
Code & cap: pass@$n-$\lvl{1} & 13.4 & 12.9 & 8.1 & 10.9 & 17.8 & 11.7 & 3.1 & 15.6 & 10.8 & 11.7 \\
 & \lvl{2}$-$\lvl{1} & $-2.1$ & $-0.8$ & $+0.1$ & $+4.1$ & $-2.6$ & $-2.0$ & $-1.6$ & $-1.5$ & $\mathbf{+4.2}$ & $\mathbf{-6.3}$ \\
 & \lvl{3}$-$\lvl{1} & $\mathbf{-5.3}$ & $\mathbf{-3.0}$ & $-1.3$ & $+1.2$ & $\mathbf{-4.4}$ & $\mathbf{-5.9}$ & $\mathbf{-5.1}$ & $-3.6$ & $-0.7$ & $\mathbf{-5.3}$ \\
 & \lvl{3$'$}$-$\lvl{1} & $\mathbf{-4.3}$ & $\mathbf{-2.9}$ & $\mathbf{-3.4}$ & $+4.5$ & $\mathbf{-5.6}$ & $-3.7$ & $\mathbf{-3.8}$ & $-2.6$ & $+0.9$ & $\mathbf{-7.3}$ \\
 & \lvl{4}$-$\lvl{1} & $\mathbf{-4.7}$ & $\mathbf{-2.7}$ & $-1.3$ & $-0.2$ & $-2.6$ & $\mathbf{-8.5}$ & $\mathbf{-5.4}$ & $-1.4$ & $\mathbf{+3.0}$ & $\mathbf{-5.7}$ \\
\addlinespace[2pt]
 & tokens, \lvl{1} & 10.6 & 15.3 & 46.2 & 91.5 & 12.0 & 32.8 & 133.9 & 13.3 & 10.5 & 9.7 \\
 & tokens, \lvl{3} & 11.8 & 14.2 & 35.1 & 62.4 & 12.0 & 23.4 & 91.5 & 12.7 & 10.8 & 10.4 \\
\addlinespace[4pt]
Multi-hop QA & cap: pass@$n-$\lvl{1} & 6.1 & 6.7 & 5.5 & 7.0 & 7.8 & 6.7 & 5.5 & 11.8 & 5.7 & 9.2 \\
 & \lvl{2}$-$\lvl{1} & $\mathbf{+9.2}$$^{\dagger}$ & $-0.8$ & $-1.4$ & $-2.1$ & $\mathbf{-4.0}$ & $-2.6$ & $-2.0$ & $+0.0$ & $-0.5$ & $-0.9$ \\
 & \lvl{3}$-$\lvl{1} & $\mathbf{+7.2}$$^{\dagger}$ & $\mathbf{-3.1}$ & $\mathbf{-4.0}$ & $-2.1$ & $\mathbf{-4.7}$ & $\mathbf{-7.7}$ & $\mathbf{-7.2}$ & $\mathbf{-3.6}$ & $\mathbf{-3.8}$ & $-2.5$ \\
 & \lvl{3$'$}$-$\lvl{1} & $\mathbf{+7.5}$$^{\dagger}$ & $\mathbf{-3.1}$ & $\mathbf{-3.2}$ & $-3.3$ & $\mathbf{-3.5}$ & $\mathbf{-7.5}$ & $-4.0$ & $\mathbf{-3.9}$ & $-2.0$ & $\mathbf{-3.3}$ \\
 & \lvl{4}$-$\lvl{1} & $\mathbf{+6.9}$$^{\dagger}$ & $\mathbf{-3.5}$ & $\mathbf{-3.0}$ & $-1.5$ & $\mathbf{-7.2}$ & $\mathbf{-6.6}$ & $\mathbf{-8.7}$ & $-2.6$ & $\mathbf{-3.3}$ & $\mathbf{-3.5}$ \\
\addlinespace[2pt]
 & tokens, \lvl{1} & 11.9 & 13.2 & 18.3 & 19.3 & 12.6 & 10.9 & 15.6 & 12.0 & 12.7 & 12.6 \\
 & tokens, \lvl{3} & 14.3 & 16.4 & 25.4 & 29.3 & 14.3 & 11.7 & 18.1 & 13.7 & 14.3 & 14.2 \\
\bottomrule
\end{tabular}

\end{table*}

\begin{figure}[t]
\centering
\includegraphics[width=\linewidth]{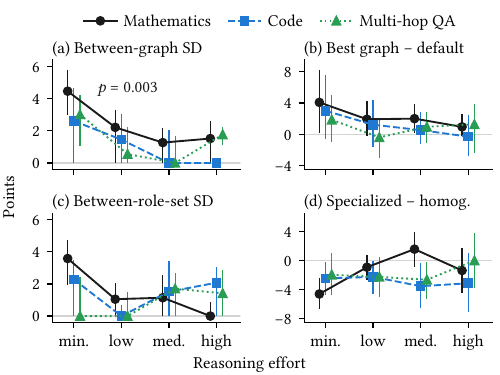}
\caption{\textbf{Topology and role levers against effort.} SDs are net of resampling noise; default: the default chain. $p$: Holm, minimal to medium, mathematics.}
\Description{Four panels showing the structural standard deviations and contrasts for the topology and role levers as functions of effort level, one line per domain.}
\label{fig:levers}
\end{figure}

Both levers that automatic design searches shrink with effort, because majority voting already opens the channel each one acts through (Figure~\ref{fig:levers}; Appendix~C). Topology acts through the number of independent derivations that reach the LLM Aggregator (Proposition~\ref{prop:p3}). At low effort the parallel graph carries $2.4$ answering sources per run against $0.3$ for the chain, and its gap over the chain on mathematics shrinks from $7.6$ points at minimal effort to about zero at high effort. The between-graph SD on mathematics falls from $4.5$ to $1.3$ points between minimal and medium effort (Holm $p=0.003$), and above minimal effort the best graph never reliably beats voting. Roles act through answer diversity, which resampling already supplies (Section~\ref{sec:res-mech}), and no interval for the role contrast pooled over shapes lies wholly above zero. One of 24 exploratory contrasts by shape favors default roles (Appendix~C). On the matched mathematics groups its magnitude falls from $5.6$ to $1.6$ points between minimal and medium effort (sign-free test, $p=0.045$; one-sided test in Appendix~C). On code and question answering a small cost remains, consistent with role sets that leave fewer nodes answering the question. On the star the difference narrows once we match answering sources. With nodes and calls matched as well, three different producer roles and three Direct Solvers differ by $-1.6$ to $+0.9$ points on mathematics and question answering at the four effort levels. A gain of 3 points is ruled out in each case. In the main design, seven-node role sets with three answering nodes differ from three Direct Solvers by $-3.4$ to $+1.7$ points on the three tasks up to medium effort. Every interval contains zero (Appendix~C).

\subsection{Within-Question Randomness by Task}\label{sec:res-regimes}

\begin{figure}[t]
\centering
\includegraphics[width=\linewidth]{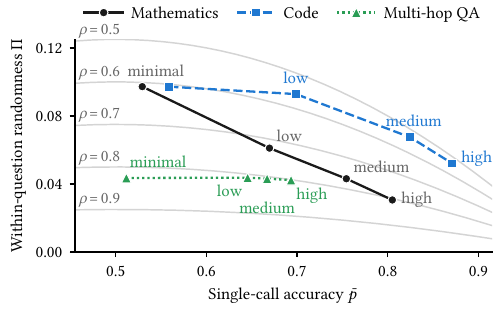}
\caption{\textbf{Accuracy $\bar p$ against within-question randomness $\Pi$, gpt-5-nano, minimal to high effort.} Gray: constant error correlation $\rho$, $\Pi=(1-\rho)\bar p(1-\bar p)$.}
\Description{Three paths, one per domain, in the plane of accuracy and within-question randomness, over gray curves of constant correlation. The mathematics path falls steeply across the curves, the code path moves right along one curve, and the question-answering path is flat near the bottom.}
\label{fig:regimes}
\end{figure}

How effort changes the randomness that structure selects from depends on the task (Figure~\ref{fig:regimes}). We measure accuracy, $\Pi$ and $\rho$ from the single-agent resamples of every question of a domain and split the change of $\ln\Pi$ from minimal to high effort by Equation~\eqref{eq:pidecomp} into its polarization and ceiling terms.

\textit{Mathematics, a polarizing task.} $\Pi$ falls from 0.097 to 0.031 and $\rho$ rises from 0.61 to 0.81, while the between-question variance changes little. Of the fall of 1.16 in $\ln\Pi$, 0.69 comes from polarization and 0.46 from the ceiling, as questions become reliably solved or reliably failed and independent agents come to make the same errors.

\textit{Code, a ceiling task.} $\Pi$ falls from 0.097 to 0.052 as accuracy rises from 56\% to 87\%, but $\rho$ stays near 0.55, so the fall of 0.62 in $\ln\Pi$ comes from the ceiling term ($-0.79$) while the polarization term works against it ($+0.16$). Calls retain similar error correlation. The remaining randomness leaves room for the possible gain on code at high effort (Section~\ref{sec:res-ladder}).

\textit{Question answering, a pre-polarized task.} At minimal effort $\rho$ is already 0.83 and $\Pi$ only 0.044, half the value of the other two domains. Up to high effort $\ln\Pi$ moves by 0.03, because effort turns questions from reliably failed into reliably solved without passing through the middle.

The selection gain follows $\Pi$ across the three regimes, as Proposition~\ref{prop:p1} predicts. Majority voting adds 8.1 points over one call on mathematics and 6.5 on code at minimal effort and 0.4 at high effort, but never more than 2.4 on question answering, whose $\Pi$ is small throughout. On question answering at minimal effort the homogeneous MAS reaches 62.6\%, above the 59.5\% of an oracle over the majority-voting samples. The bound is stated for candidates drawn like the baseline call, and a call under a node prompt is more accurate than the baseline there (Section~\ref{sec:res-ladder}). From low effort on every rung is back under the cap.

\subsection{Mechanism Within Each Task}\label{sec:res-mech}\label{sec:res-theory}

We compare the observed gains with the selection bounds of Section~\ref{sec:theory} (Table~\ref{tab:ladder}; Appendix~C). Over the 30 combinations of model, task and effort, no rung exceeds an oracle choosing among the same $n$ single-agent samples beyond its 95\% interval. $\Pi$, estimated from the majority-voting samples themselves, predicts what majority voting buys over one call (Spearman $r=0.88$, leaving out question answering at minimal effort), and two samples per question already rank it ($r=0.93$ against all samples). Yet $\Pi$ barely ranks the best structural gain over voting ($r=-0.03$). The bound applies to selection from baseline samples. A new prompt can change the candidate distribution. The cap of Table~\ref{tab:ladder}, the oracle minus \lvl{1}, is 3 to 18 points in every combination, yet a rung reliably beats majority voting only on question answering at minimal effort and for gpt-6-luna.

The LLM Aggregator realizes little of that cap because it selects, and it follows its inputs. From low effort on, its answer is one of its candidates' answers in 96 to 97\% of question-answering runs, and correct answers from outside the candidate set add under one point. At these effort levels, when every upstream answer is wrong, it is right in 2 to 4\% of runs on question answering and mathematics, where an independent re-derivation on the same questions would be right in 11 to 15\%. On the parallel graph it repeats a wrong answer that its inputs agree on in 75 to 89\% of runs on mathematics and code, so a graph rarely recovers from a wrong consensus. A MAS built to generate does no better. Partition-and-merge has one node that splits the question, two that each solve a part and an LLM Aggregator that composes an answer no node states. At medium effort it trails majority voting at equal calls by $5.2$ points on question answering ($1.8$ to $8.8$) and $9.1$ on mathematics ($4.3$ to $14.1$). A two-round debate on question answering differs from majority voting by $+1.3$ points at that effort ($-2.2$ to $+4.7$; Appendix~C).

On mathematics the error correlation between the answering sources of the parallel graph rises from 0.56 at minimal effort to about 0.7 above it, in line with the single-agent $\rho$ through the identity of Proposition~\ref{prop:p2}. The sources of a run are then worth 1.4 independent votes at minimal effort and about 1.2 above it. On code the correlation does not rise, from 0.54 at minimal effort to 0.51 at high. The between-graph SD stays below its envelope $(m_{\max}-1)\Pi/2$ at every effort level in both domains.

Roles add little answer diversity beyond resampling. Nodes with different roles disagree at most 0.06 more often than two resamples of one role, at every effort level in both domains. On mathematics this surplus stays flat up to medium effort while the role contrast vanishes, so the role effect at minimal effort, like the small negative contrast on code, is consistent with a difference in which nodes answer the question.

\section{Transferring the Verdict to a New Setting}\label{sec:transfer}
Will a structure beat majority voting by at least $\delta=3$ points at a chosen effort level? We estimate the answer from a stratified sample and compare it with the decision on the full set.

\textit{Resample the single agent.}\ Draw $K$ samples per question at the target effort ($K=8$ in the main design, 4 at high effort). These give the voting baseline and an estimate of $\Pi$. A selector cannot change the answer when all its candidates agree. A system that uses different prompts or generates new answers still can. We therefore sample from every stratum. With grading, the strata are all wrong, all right and mixed. Without grading we use unanimous and split answers.

\textit{Sample question and size pairs.}\ The $N$ units pair each question with each available graph size. The same question can enter twice. A unit records the difference $d_q=s_q-\lvl{1}_q$ between the rung score and the vote at that size. Rung scores can average several graph executions or held-out predictions. The budget $m$ counts pairs, so the cost in calls depends on the rung.

We allocate half the target $m$ in proportion to stratum sizes $N_h$, taking at least two units where possible. The remaining allocation is proportional to $N_h\hat\sigma_h$, where $\hat\sigma_h$ estimates the standard deviation of $d_q$ in stratum $h$. For the resulting $m_h$ units and mean $\bar d_h$ in each stratum, we estimate
\begin{equation}\label{eq:pilot}
\hat\Delta=\sum_h\frac{N_h}{N}\,\bar d_h,\qquad
\widehat{\mathrm{SE}}^2=\sum_h\Big(\frac{N_h}{N}\Big)^2\Big(1-\frac{m_h}{N_h}\Big)\frac{\hat\sigma_h^2}{m_h},
\end{equation}
with the final sample variance $\hat\sigma_h^2$ floored at $1/[4(m_h+1)]$ so that every stratum keeps a positive variance. It returns the verdict $\hat V=\ind{\hat\Delta\ge\delta}$ and its estimated failure probability
\begin{equation}\label{eq:pfail}
\hat p_{\mathrm{fail}}=\Phi\big(-|\hat\Delta-\delta|\,/\,\widehat{\mathrm{SE}}\big),
\end{equation}
where $\Phi$ is the standard normal CDF. This approximation treats the final allocation as fixed. We check its error empirically.

\textit{Validation.}\ We simulate pilots from recorded scores for 90 combinations of model, task, effort and rung. The full estimate reaches 3 points in 11 settings, so a rule that never adopts structure is right in 87.8\% and finds no gain. At $m=32$ (11\% of the mean $N$), the pilot detects 72\% of gains with 8\% false alarms. It agrees with the full decision in 90\% of pilots (88.4\% for a uniform pilot). With 64 pairs it finds 81\% and agrees in 95\%. Acting on the 32-pair pilot gains 0.51 points per setting over always using majority voting, 68\% of what adopting exactly the 11 gains would give, and 87\% with 64 pairs.

Against the remaining pairs, these pilots report 13.0\% on average and fail in 11.7\%. Agreement falls to 88.3\%, close to 88.4\% for never adopting. A second execution reproduces all 12 decisions tested. Pilots drawn from it report 14\% and fail in 9\% against the first. In 30 later settings no gain reaches 3 points. At $m=32$ the pilot agrees in 96.3\% of trials and never adopting in 100\% (Appendix~C). At high effort, the mixed stratum contains a fifth of the pairs and carries three quarters of the variance. Stratifying helps most there. Repeating the pilot at the target effort matters because the Aggregator changes with effort.

\section{Limitations}\label{sec:discussion}\label{sec:limitations}

Our multi-agent systems are cooperative. Every node is a call to one model, sees the same question and works toward the same answer. Agents that hold private information, act through tools or an environment, or pursue their own interests bring what a single call lacks, and our conclusions do not extend to such systems. Within this class the structures come from one role library and from the graphs that eight generators draw over four and seven nodes, and the tasks are three families with verifiable answers; open-ended tasks change what an aggregator selects.

The main worker is one closed model whose effort is an API setting. High effort, the second reasoning model and the anchors run a reduced design on four contexts per domain (Appendix~B). The possible gain on code at high effort rests on these four contexts. Its interval includes zero. The positive estimate comes from the 122 problems that predate the training cutoff. Only six problems are more recent.

The selection bounds assume independent baseline draws given the question. Roles can change their distribution, and an agent that generates a new solution can exceed the bound. The resamples distinguish the three regimes but do not explain why the tasks differ. The pilot evaluates stored rung scores, so its error rate need not carry over to a new search that also learns a graph from the pilot questions.

\section{Conclusion}\label{sec:conclusion}
When several calls to one model see the same question, how much does coordination add over voting? At minimal effort, homogeneous solvers and an LLM Aggregator gain 9.2 points on multi-hop question answering. A prompt change alone also helps a single call. From medium effort on we find no reliable gain on mathematics or question answering. On code at high effort the best role set and homogeneous solvers lead by 4.5 and 4.1 points, with both intervals crossing zero.

Repeated calls reveal why the opportunity for selection changes. As effort rises, mathematics questions become more consistently solved or missed, while code accuracy approaches its ceiling. On multi-hop questions the calls already tend to agree on correctness at minimal effort. Within-question randomness predicts the gain from voting but says little about which structure will beat it. For a new task, we recommend measuring that difference directly at the intended effort. A pilot targeting 32 to 64 question and graph size pairs detects 72 to 81\% of the gains of at least 3 points in the original 90 settings.

\balancelastrefpage
\bibliographystyle{ACM-Reference-Format}
\bibliography{references}
\label{bib:end}

\clearpage
\nobalance
\appendix
\setcounter{table}{0}\setcounter{figure}{0}\setcounter{equation}{0}
\renewcommand{\thetable}{S\arabic{table}}
\renewcommand{\thefigure}{S\arabic{figure}}
\renewcommand{\theequation}{S\arabic{equation}}
\makeatletter %
\renewcommand{\theHtable}{S\arabic{table}}
\renewcommand{\theHfigure}{S\arabic{figure}}
\renewcommand{\theHequation}{S\arabic{equation}}
\makeatother

\section{Proofs and further results for Section 3}\label{sec:supp-proofs}
Propositions and assumptions are numbered as in the main text, which states each result without proof; this section gives the derivations and further bounds. Throughout, $q$ is a random question, $p_q=p_q(e)\in[0,1]$ is the success probability of a baseline call at effort $e$, $\pbar=\E_q[p_q]$, $\Pol=\E_q[p_q(1-p_q)]$ is the within-question randomness, and $\epsilon_q$ is the off-mode mass of common-mode concentration.

\subsection{Proposition 3.1}

\paragraph{(a) Oracle headroom.}
Conditionally on $q$ the $k$ samples are independent, so $\Pr[\text{some sample correct}\mid q]=1-(1-p_q)^k$. A selection-type aggregator is correct only on that event, hence $\Acc\le\E_q[1-(1-p_q)^k]=\pbar+H_k$ with $H_k=\E_q[1-(1-p_q)^k-p_q]$. For $p\in[0,1]$,
\[
1-(1-p)^k-p=(1-p)\bigl(1-(1-p)^{k-1}\bigr)\le(1-p)\,(k-1)p ,
\]
by Bernoulli's inequality $(1-p)^{k-1}\ge1-(k-1)p$. Applying $\E_q[\cdot]$ gives $H_k\le(k-1)\Pol$. The ratio $\bigl(1-(1-p)^{k-1}\bigr)/((k-1)p)$ decreases from $1$ at $p\to0$ to $1/(k-1)$ at $p=1$, so the second bound is tight as $p_q\to0$. A sharper form is $H_k\le\E_q[(1-p_q)\min\{1,(k-1)p_q\}]$.

\paragraph{(b) Majority vote.}
Let $k=2j+1$, $S_k\sim\mathrm{Bin}(k,p)$, $\MV_k(p)=\Pr[S_k\ge j+1]$ and $\bar q=1-p$. Adding two votes changes the majority outcome only when the first $k$ votes are split $j$ against $j+1$: if $S_k\ge j+2$ the majority of $k+2$ is secured, if $S_k\le j-1$ it is lost, if $S_k=j+1$ it is lost only when both new votes are wrong, and if $S_k=j$ it is won only when both are correct. Hence
\begin{align}
\MV_{k+2}(p)-\MV_k(p)&=\binom{k}{j}p^{j}\bar q^{\,j+1}p^2-\binom{k}{j+1}p^{j+1}\bar q^{\,j}\bar q^{\,2}\notag\\
&=\binom{k}{j+1}(p\bar q)^{j+1}(p-\bar q),\label{eq:mvinc}
\end{align}
using $\binom{k}{j}=\binom{k}{j+1}$. The increment has the sign of $2p-1$, so $\MV_k(p)$ is increasing in $k$ for $p>\tfrac12$ and decreasing for $p<\tfrac12$ (Condorcet). Since $\MV_1(p)=p$, $\MV_k(p)\ge p$ when $p\ge\tfrac12$ and $\MV_k(p)\le p$ when $p\le\tfrac12$. Therefore
\[
|\MV_k(p)-p|\le\begin{cases}1-p\le2p(1-p)&p\ge\tfrac12,\\ p\le2p(1-p)&p\le\tfrac12,\end{cases}
\]
i.e.\ $|\MV_k(p)-p|\le\min(p,1-p)\le2p(1-p)$, and $|\Acc_{\MV,k}-\pbar|\le\E_q[|\MV_k(p_q)-p_q|]\le2\Pol$. Numerically the best constant in $|\MV_k(p)-p|\le c_k\,p(1-p)$ is $c_3=1.00$, $c_5=1.03$, $c_7=1.09$, $c_{51}=1.48$, so $2$ is safe for every odd $k$. In the limit $k\to\infty$, $\Acc_{\MV,\infty}-\pbar=\E_q[(1-p_q)\ind{p_q>\tfrac12}]-\E_q[p_q\ind{p_q<\tfrac12}]$, which also vanishes under polarization.

\paragraph{(c) Multiclass plurality.} The binary bound of (b) holds uniformly in $k$. For multiclass plurality, common-mode concentration gives $|\Acc-\pbar|\le2\E[\epsilon_q]$ for every $k$: the modal answer decides the plurality unless the off-mode answers outweigh it, and on each question that failure has probability at most $2\epsilon_q$. Both $2\Pol$ and $2\E[\epsilon_q]$ are small whenever $\Pol$ and $\E[\epsilon_q]$ are, whatever the effort level.

\subsection{Proposition 3.2}

\paragraph{(a)} For exchangeable $X_1,\dots,X_k$ with nonnegative correlation, $\Var X_i=\pbar(1-\pbar)$ and $\Cov(X_i,X_j)=\rho\,\pbar(1-\pbar)$, $\Var\bigl(\tfrac1k\sum X_i\bigr)=\tfrac{1}{k^2}\bigl[k+k(k-1)\rho\bigr]\pbar(1-\pbar)=\pbar(1-\pbar)\tfrac{1+(k-1)\rho}{k}$, which equals $\pbar(1-\pbar)/\keff$ with $\keff=k/(1+(k-1)\rho)$. This is the bias--variance--covariance form of ensemble variance~\cite{ueda1996generalization}, $\tfrac1k\overline{\Var}+(1-\tfrac1k)\overline{\Cov}$.

\paragraph{(b)} For sources, $X_i\perp X_j\mid q$, so $\E[X_iX_j]=\E_q[\E[X_i\mid q]\E[X_j\mid q]]=\E_q[p_q^2]$ and $\Cov(X_i,X_j)=\E_q[p_q^2]-\pbar^2=\Var_q(p_q)$. Dividing by $\Var X_i=\pbar(1-\pbar)$ gives $\rho=\Var_q(p_q)/(\pbar(1-\pbar))$. The law of total variance, $\Var X=\E_q[\Var(X\mid q)]+\Var_q(\E[X\mid q])$, is $\pbar(1-\pbar)=\Pol+\Var_q(p_q)$, hence $\rho=1-\Pol/(\pbar(1-\pbar))$ and $H_k\le(k-1)\Pol=(k-1)(1-\rho)\pbar(1-\pbar)$. For fixed $k>1$ and $\pbar\in(0,1)$, $\Pol\to0$ iff $\rho\to1$ iff $\keff\to1$.

\paragraph{Second estimator of~$\Pol$.} For two homogeneous sources, \[\Pr[\text{exactly one correct}]=\E_q[2p_q(1-p_q)]=2\Pol.\]

\paragraph{Unbiased estimation.} With $n$ resamples per question and $\hat p_q$ the sample mean, the expectation of $\hat p_q(1-\hat p_q)$ is $p_q(1-p_q)(n-1)/n$, so $\hat\Pol=\tfrac{n}{n-1}\operatorname{mean}_q\hat p_q(1-\hat p_q)$ is unbiased; pass@$k$ for $k\le n$ is estimated without bias by $1-\binom{n-c_q}{k}/\binom{n}{k}$ with $c_q$ the number of correct resamples~\cite{chen2021codex}.

\paragraph{Regimes and heterogeneous roles.} When $\rho$ is already high at the lowest effort, the sources are nearly redundant at every level, which is the pre-polarized regime of the main text. With heterogeneous roles the common covariance is replaced by pair-specific covariances $\Cov_q(p_q^{(r)},p_q^{(s)})$, where $p_q^{(r)}$ is the success probability under role prompt $r$; the corresponding headroom is given under Proposition~3.4 (heterogeneous headroom).

\subsection{Proposition 3.3}

\paragraph{Node model.} Sources emit a fresh derivation. A non-source node $i$ with in-neighbors $N^-(i)$ emits a fresh derivation with probability $w_i$ and otherwise one of the messages $\{a_j:j\in N^-(i)\}$, chosen by an arbitrary rule that may depend on the messages' content. Given $q$, fresh derivations are iid baseline draws with success probability $p_q$. The copy or refresh decisions are independent of these draws. Choices among inputs may depend on their content.

\paragraph{(i) Lemma.} Every $a_i$ equals a fresh derivation made at some node of $\anc(i)\cup\{i\}$. The proof is by induction along a topological order. Sources are fresh, and a non-source either makes a fresh derivation or copies $a_j$ for some $j\in N^-(i)\subseteq\anc(i)$, which by induction is a fresh derivation at a node of $\anc(j)\cup\{j\}\subseteq\anc(i)$. Hence $a_F$ is one of the fresh derivations in $\anc(F)\cup\{F\}$, selected by the composition of the nodes' rules. Fix the copy or refresh decisions before seeing any answers. Work backward from $F$, following every incoming edge at a copying node and stopping at a fresh draw. Count each distinct draw once. This pool includes all choices available to intermediate selectors, even those they discard. Its size $M$ is at most $m(G)$, the maximum over decision patterns. Conditional on the pattern and $q$, all $M$ candidates fail with probability $(1-p_q)^M$. Thus $\Acc(G)\le\E_q[1-(1-p_q)^{m(G)}]$ and $m(G)\le|\anc(F)|+1\le n$.

\paragraph{(ii) Between-graph bound.} Under no-harm, $\pbar\le\Acc(G)\le\pbar+H_{m(G)}\le\pbar+H_{m_{\max}}$ for every graph $G$ on the node set, with $m_{\max}=\max_G m(G)\le n$ and $H_m$ increasing in $m$. For two graphs, $|\Acc(G)-\Acc(G')|\le H_{m_{\max}}\le(m_{\max}-1)\Pol$ by Proposition~3.1(a). For a random variable supported on an interval of length $L$, Popoviciu's inequality gives variance $\le L^2/4$; applied to $\Acc(G)$ under any distribution on graphs, $\mathrm{SD}\le H_{m_{\max}}/2\le(m_{\max}-1)\Pol/2$. For the sample standard deviation (ddof\,1) of $g$ graphs the bound is multiplied by $\sqrt{g/(g-1)}$ ($1.069$ for $g=8$).

\emph{Role of no-harm.} Without it, the selection model admits an adversarial rule that picks a wrong answer whenever one exists, giving $\Acc(G)=\E_q[p_q^{m}]$; for $p_q\equiv\tfrac12$ and $m=3$ the range between this and the oracle is $0.875-0.125=0.75>(m-1)\Pol=0.5$. No-harm holds exactly for oracle and random LLM Aggregators and for copying LLM Aggregators whose choice ignores content, because such a choice among conditionally i.i.d.\ draws is one draw, and it holds for any rule that is at least as good as a random choice on average. A binary majority vote can fall below a random choice on questions with $p_q<\tfrac12$, by at most $2\Pol$ in total by Proposition~3.1(b), so the range is at most $(m_{\max}-1)\Pol+2\Pol$.

\paragraph{(iii) Regimes.} If all nodes upstream of $F$ derive afresh, $F$ can only copy a direct input or derive afresh. Thus $m(G)\le\max\{1,\indeg(F)\}$, giving one candidate for a chain and at most $n-1$ for a star. If every non-source copies, the pool consists of all sources with a path to $F$, one for a chain and $n-1$ for a star. In a layered dense graph each intermediate node selects among several source answers; if the selection follows the local majority and the first layer happens to agree, every downstream node sees unanimity and the system reproduces the informational cascade of Bikhchandani et al.~\cite{bhw1992cascades}, in which the first few derivations decide the collective answer and later nodes add no information. In both regimes $m(G)\le n$ and the graph enters only through $m(G)$ and the selection rule.

\paragraph{(iv) Envelope from candidate membership.} Candidate membership alone places $\Acc(G)$ between $\E_q[p_q^{M}]$ and $1-\E_q[(1-p_q)^{M}]$ for a pool of $M$ candidates, which gives $\mathrm{SD}_G\le\E_q[1-p_q^{M}-(1-p_q)^{M}]/2\le M\Pol/2$ for $M\ge2$. To see the last inequality, arrange the correctness indicators on a circle. Whenever they differ, some correct indicator precedes an incorrect one. Each of the $M$ edges has this event with probability $p_q(1-p_q)$ conditional on $q$. Apply the union bound and average over questions.

\paragraph{(v) Self-weight route.} Let $w_F$ be the probability that the LLM Aggregator $F$ makes a fresh derivation instead of copying an input. If fresh outputs of $F$ ignore all upstream content, $F$'s output equals its standalone draw with probability at least $w_F$, so every graph's answer distribution lies within total variation $1-w_F$ of $F$'s standalone distribution, and this gap decreases in $e$ whenever $w_F$ increases in $e$. The following test detects an $F$ whose derivation conditions on upstream content.

\paragraph{Independent re-derivation test.} If $F$ makes a fresh derivation independent of its $m$ upstream messages, then, conditional on all $m$ upstream answers being wrong, $F$ is correct with probability $\E_q[p_q(1-p_q)^m]/\E_q[(1-p_q)^m]$ (the posterior over questions given $m$ failures). An observed rescue rate above this value measures conditional improvement, in which the wrong upstream answers help $F$.

\paragraph{Chain remark.} In a chain whose nodes copy or re-derive without conditioning on the upstream answer, the output is marginally one fresh derivation, so $\Acc=\pbar$ for every self-weight. If a node instead re-derives conditionally, with rescue probability $r_q$ on a wrong input and damage probability $d_q$ on a correct input, the chain is a two-state Markov chain and after $L$ transitions the accuracy for $r+d>0$ is $\tfrac{r}{r+d}+(1-r-d)^L\bigl(p-\tfrac{r}{r+d}\bigr)$ per question. If $r=d=0$ it stays at $p$. Improvement requires $r_q(1-p_q)>d_q p_q$.

\subsection{Proposition 3.4}

\paragraph{Surplus identity.} Let $\pi^r=\pi_e(\cdot\mid q,r)$. Two independent samples under $r$ and $r'$ disagree with probability $D(r,r')$, where $D(r,r')=1-\sum_a\pi^r(a)\pi^{r'}(a)$. Then
\begin{align*}
D(r,r')-\tfrac12[D(r,r)+D(r',r')]&=\tfrac12\sum_a\pi^r(a)^2+\tfrac12\sum_a\pi^{r'}(a)^2\\
&\quad-\sum_a\pi^r(a)\pi^{r'}(a)\\
&=\tfrac12\|\pi^r-\pi^{r'}\|_2^2 .
\end{align*}
The empirical surplus in the main text compares pairs of different roles in the same run with resampled pairs of one role, which estimates the average of this quantity over role pairs and questions.

\paragraph{Bounds under common-mode concentration.} Let $a^*$ be the common mode, so that $\pi^r(a^*)\ge1-\epsilon_q$ and $\pi^{r'}(a^*)\ge1-\epsilon_q$, and write $x=1-\pi^r(a^*)$ and $y=1-\pi^{r'}(a^*)$ for the off-mode masses. With $\|\cdot\|_1$, $\|\cdot\|_2$ and $\|\cdot\|_\infty$ the sum, Euclidean and maximum norms over answers, $\|\pi^r-\pi^{r'}\|_1\le|x-y|+x+y=2\max(x,y)\le2\epsilon_q$, so $\mathrm{TV}(\pi^r,\pi^{r'})\le\epsilon_q$ and $|p_q^{(r)}-p_q^{(r')}|\le\epsilon_q$. Every coordinate satisfies $|\pi^r(a)-\pi^{r'}(a)|\le\epsilon_q$ (at $a^*$ both masses lie in $[1-\epsilon_q,1]$, elsewhere in $[0,\epsilon_q]$), so $\|\pi^r-\pi^{r'}\|_2^2\le\|\pi^r-\pi^{r'}\|_1\|\pi^r-\pi^{r'}\|_\infty\le2\epsilon_q^2$ and $S\le\E[\epsilon_q^2]$, quadratic in $\epsilon_q$. For the accuracy bound, couple each role-conditioned sample with a baseline sample under $r_0$ that coincides with it except with probability $\mathrm{TV}(\pi_{r_i},\pi_{r_0})$; the input to the aggregation rule then changes with probability at most $\sum_i\mathrm{TV}(\pi_{r_i},\pi_{r_0})$, which bounds the change in accuracy by $\sum_i\E[\mathrm{TV}(\pi_{r_i},\pi_{r_0})]\le n\,\E[\epsilon_q]$.

\paragraph{Extension to graphs.} The result extends to actual DAGs when complete messages, including support and critic outputs and the baseline prompt, are conditionally invariant to roles.

\paragraph{Heterogeneous headroom.} For $k$ conditionally independent samples with success probabilities $p^{(1)},\dots,p^{(k)}$ on $q$, the oracle gain over a uniformly random member is
\begin{align*}
1-\prod_i(1-p^{(i)})-\tfrac1k\sum_j p^{(j)}
&=\tfrac1k\sum_j(1-p^{(j)})\Bigl(1-\prod_{i\ne j}(1-p^{(i)})\Bigr)\\
&\le\tfrac1k\sum_j(1-p^{(j)})\sum_{i\ne j}p^{(i)}\\
&=(k-1)\operatorname{mean}_{i\ne j}\,p^{(i)}(1-p^{(j)}),
\end{align*}
by the union bound $1-\prod_{i\ne j}(1-p^{(i)})\le\sum_{i\ne j}p^{(i)}$. Applying $\E_q[\cdot]$ gives the bound $(k-1)\Pol_{\mathrm{role}}$, and $\Pol_{\mathrm{role}}$ is half the mean over ordered pairs of $\Pr[i\text{ correct},j\text{ wrong}]+\Pr[j\text{ correct},i\text{ wrong}]$, i.e.\ half the mean pairwise complementarity. With identical roles it reduces to $(k-1)\Pol$.

\subsection{A cap on every rung}
The four propositions combine into the bound that \mainobj{Section}{sec:theory}{3} states in words.

\paragraph{Corollary (within-question randomness caps every added layer).}
If the candidates of every configuration come from a pool of at most $M\ge n$ conditionally iid baseline derivations, each final answer selects among its candidates, and complete messages are conditionally invariant to roles, then every rung $\mathrm{L}j$ satisfies $\Acc(\mathrm{L}j)-\pbar\le(M-1)\Pol+n\,\E[\epsilon_q]$, and its gain over compute-matched majority voting is at most $(M-1)\Pol+(n+2)\E[\epsilon_q]$.

\paragraph{Proof.}
For L1 and L2, Proposition~3.1 gives $\Acc-\pbar\le H_M\le(M-1)\Pol$, since $H_k$ increases in $k$. For L4, every graph's accuracy is at most $\pbar+H_M$ under the same pool (the upper end of the interval in Proposition~3.3(ii)), so choosing the best graph adds nothing beyond $H_M$. For L3, Proposition~3.4 adds at most $\sum_i\E[\mathrm{TV}(\pi_{r_i},\pi_{r_0})]\le n\,\E[\epsilon_q]$. By Proposition~3.1(c), $\Acc(\mathrm{L1})\ge\pbar-2\E[\epsilon_q]$ for plurality, so the gain of any configuration over compute-matched majority voting is at most $(M-1)\Pol+(n+2)\E[\epsilon_q]$. An LLM Aggregator that re-derives instead of selecting follows the self-weight route of Proposition~3.3(v): every graph's accuracy lies within $1-w_F$ of the LLM Aggregator's standalone accuracy, and a same-candidate decomposition of the LLM Aggregator against a vote over the same inputs measures its selection, rescue and damage.

\FloatBarrier
\section{Experimental setup}\label{sec:supp-details}

This section gives the full design summarized at the start of \mainobj{Section}{sec:setup}{4}: the nodes, tasks and models (Section~\ref{sec:supp-design}), the benefit ladder and the two structural levers (Section~\ref{sec:supp-levers}), and the statistical analysis (Section~\ref{sec:supp-stats}).

\subsection{Nodes, tasks and models}\label{sec:supp-design}

\paragraph{Roles, graphs and nodes.}
Every MAS is built from one library of 14 role prompts in five types: four support, four producer, three critic and two aggregator roles, and the LLM Aggregator $F$, which reads the upstream answers and returns the final one. A \emph{group} is a (context, $n$) pair with $n\in\{4,7\}$ nodes, where a context is a problem source and difficulty band. Each group has 32 questions (30 in one Omni-MATH context) and one default role set $V$, the LLM Aggregator plus $n-1$ roles drawn uniformly from the sets that satisfy the library's composition rules. A configuration is a DAG over the nodes with $F$ as its only sink, and each node sees the question and the answers of its in-neighbors. Effort comparisons reuse the graphs, role sets and questions in each shared group. Both sizes of a context use the same questions.

\paragraph{Tested design space.}
Each group draws its own default role set and its own graphs, and the role lever adds four random role sets and the homogeneous set per group. Over the 42 groups the two levers run 634 distinct role-labeled DAGs, 334 in the topology lever and 306 in the role lever. They cover 94 topologies up to isomorphism, 15 at $n=4$ and 79 at $n=7$, and 188 role sets, 84 and 104, not counting the homogeneous sets. Every effort level replays the same graphs and role sets. The $n=4$ and $n=7$ groups of a context share their question set, so the two graph sizes are compared on identical questions.

\paragraph{Role library.}
Table~\ref{tab:roles} lists the 14 roles in library order, which is also the order of the default chain. A role set for $n$ nodes adds $n-1$ roles other than the LLM Aggregator to $F$ and must contain at least one producer (two when $n\ge6$), at most $\lfloor (n-1)/2\rfloor$ critics and at most one aggregator (two when $n\ge6$). Producers, aggregators and the LLM Aggregator end with a final answer, and support and critic roles send messages without one.

\begin{table}[tb]
\caption{\textbf{The role library in library order, which is also the order of the default chain.}}
\label{tab:roles}
\small
\begin{tabular}{rll}\toprule
 & Role & Type \\ \midrule
1 & Problem Analyst & support \\
2 & Decomposer & support \\
3 & Strategy Planner & support \\
4 & Evidence Collector & support \\
5 & Direct Solver & producer \\
6 & Plan Implementer & producer \\
7 & Alternative-Method Solver & producer \\
8 & Step Verifier & critic \\
9 & Test Designer & critic \\
10 & Requirement Auditor & critic \\
11 & Reviser & producer \\
12 & Consistency Selector & aggregator \\
13 & Synthesizer & aggregator \\
14 & LLM Aggregator & LLM Aggregator \\ \bottomrule
\end{tabular}
\end{table}

\paragraph{Prompts.}
A node's system prompt is its role text followed by an input rule and a domain-specific instruction. Its user message holds the task followed by the outputs of its in-neighbors, each labeled with the sending role. Single calls use a tuned single-agent prompt per domain.

\paragraph{Repository.}
The repository~\cite{wang2027archive} provides the 14 role prompts, input rules, domain instructions, single-agent prompts, question identifiers, seeds and analysis scripts. The release stores the main study's outputs, grades and token counts. For AFlow, the two search reports include the selected workflows, prompts, validation scores and test results used to reproduce Table~\ref{tab:aflow}.

\paragraph{Tasks.}
Mathematics (M) has two MATH contexts at level 5 (geometry and intermediate algebra) and seven Omni-MATH contexts in two difficulty bands, 18 groups in all. Code (C) has eight Codeforces contexts with ratings 800--2199, 16 groups in all. Multi-hop question answering (Q), a secondary domain outside the Holm family, has four contexts (HotpotQA bridge and comparison questions, MuSiQue two-hop and three-to-four-hop questions), 8 groups and 128 questions, each with its supporting paragraphs in the prompt with numbered sentences. Every claim compares effort levels of one model on the same questions, and Section~\ref{sec:supp-strata} splits the code problems by contest date at June 2024.

\paragraph{Grading.}
A mathematics answer is the last boxed expression, compared with the reference answer by the symbolic checker Math-Verify. Code is extracted from the final answer and run in a sandbox against the problem's hidden tests, and a program counts as correct when it passes every test within the problem's time limit. A question-answering answer is the text after the final answer marker, scored by exact match after lower-casing and removing articles and punctuation. An answer that cannot be graded counts as wrong; calls that fail at the API are retried, and only completed calls are scored.

\paragraph{Models and effort levels.}
The main worker is gpt-5-nano (the 2025-08-07 snapshot), a reasoning model whose API exposes four effort levels, minimal, low, medium and high, for the same model. The second model is gpt-oss-20b, an open-weight reasoning model with low, medium and high effort, served on our own GPUs. gpt-6-luna runs with reasoning off (none) and on (low), and gpt-4.1-nano, a model without reasoning, is an anchor that separates the absence of reasoning from a weaker model. The effort setting is observable in the tokens of a call: on mathematics one gpt-5-nano call spends on average 0, 1.6, 7.9 and 17.8 thousand reasoning tokens from minimal to high effort, and 1.2, 2.2, 8.5 and 18.4 thousand tokens in all, over all questions. On the four-context subset a call at high effort spends 20.5 thousand tokens, the value behind the high-effort column of \mainobj{Table}{tab:ladder}{2}. High effort runs on a subset of four contexts per domain at $n=4$, and the other models run on the same contexts at both sizes, gpt-oss-20b at medium and high effort with a reduced design (Table~\ref{tab:design}). Answering roles are capped at 6k output tokens and support and critic roles at 4k at minimal and low effort, 32k and 20k at medium and 96k and 48k at high (64k and 32k on question answering); single calls are capped at 16k, 32k and 96k (64k on question answering). gpt-oss-20b uses 32k and 20k at low and medium effort and 64k and 32k at high, and its runs on mathematics and code with a truncated call at medium or high effort are re-run once at higher caps (Section~\ref{sec:supp-cost}). Truncated outputs are graded as they are, so an answer cut off by the cap counts as wrong. For gpt-5-nano the caps cut off at most 2.1\% of single calls and 1.5\% of graph calls at any effort level; for gpt-oss-20b at high effort, 2.7\% of single calls and 2.2\% of graph calls on mathematics and code stay truncated after the re-runs, and on question answering 2 of its 9{,}460 calls.

\begin{table}[tb]
\caption{\textbf{One model, one role library and one question set run at every effort level.} Models: gpt-5-nano, gpt-oss-20b, gpt-6-luna and gpt-4.1-nano. Full: all 34 groups of mathematics and code. Subset: four contexts per domain. $r_2$: share of cells run twice ($0.25$ unless marked). SA$\times k$: single-agent resamples per question. Runs: completed graph runs and single-agent samples. Question answering (QA, 8 groups) runs the full topology and role design at every effort level of gpt-5-nano (only at $n=4$ at high effort) and of gpt-6-luna. As in M, C: the design of the model's mathematics and code rows at each effort level. $^\dagger$Four graphs (the default chain, a shuffled chain, the parallel graph and the dense graph) at $n=4$.}
\label{tab:design}
\small
\setlength{\tabcolsep}{3.5pt}
\begin{tabular}{llllr}\toprule
Model, effort & Topology & Roles & SA$\times k$ & Runs \\ \midrule
5-nano, minimal & full, $r_2{=}0.5$ & full & $\times8$ & 31{,}168 \\
5-nano, low     & full               & full & $\times8$ & 29{,}019 \\
5-nano, medium  & full               & subset & $\times8$ & 21{,}754 \\
5-nano, high    & subset, $n{=}4$    & subset, $n{=}4$ & $\times4$ & 8{,}043 \\
5-nano, QA, all & full & full & $\times8$/$\times4$ & 24{,}237 \\
\addlinespace[3pt]
oss-20b, low    & subset & subset & $\times8$ & 13{,}691 \\
oss-20b, medium & subset$^\dagger$ & subset, $n{=}4$ & $\times8$ & 6{,}664 \\
oss-20b, high   & subset$^\dagger$ & subset, $n{=}4$ & $\times4$ & 5{,}640 \\
oss-20b, QA, all & as in M, C & as in M, C & $\times8$/$\times4$ & 12{,}793 \\
\addlinespace[3pt]
6-luna, none    & subset & subset & $\times8$ & 13{,}684 \\
6-luna, low     & subset & subset & $\times8$ & 13{,}691 \\
6-luna, QA, both & full & full & $\times8$ & 13{,}566 \\
\addlinespace[3pt]
4.1-nano, none  & subset & subset & $\times8$ & 13{,}691 \\
4.1-nano, QA, none & full & full & $\times8$ & 6{,}783 \\
\bottomrule
\end{tabular}
\end{table}

\paragraph{Reduced designs.}
High effort, the medium-effort role lever and the second and anchor models run on a subset of four contexts per domain. On mathematics they are MATH geometry (level 5) and Omni-MATH Algebra (high band), Applied Mathematics (high band) and Discrete Mathematics (low band); on code the Codeforces data-structures, dynamic-programming and greedy/constructive contexts (high rating band) and the mathematics context (low band); question answering has four contexts in all and uses each of them. High effort runs only at $n=4$, so its ladder covers 128 questions per domain, against 572 (mathematics), 512 (code) and 256 (question answering) at the other effort levels; the medium-effort role lever runs both sizes on the same four contexts (256 questions). Every high-effort contrast is therefore paired within these 128 questions, and its intervals are correspondingly wider. gpt-oss-20b at medium and high effort runs four graphs (the default chain, a shuffled chain, the parallel graph and the dense graph) and the role lever at $n=4$.

\subsection{Design of the ladder and the levers}\label{sec:supp-levers}

\paragraph{The benefit ladder.}
\lvl{0} is one call with a tuned single-agent prompt, and \lvl{1} is majority voting over $k=n$ independent calls with the same prompt~\cite{wang2022selfconsistency}.
On code, the vote is a plurality over the outputs that each sample produces on the problem's public examples, with ties broken by the earliest sample; these outputs act as answer classes, and the vote uses no expected output.
\lvl{2} is a homogeneous MAS on the chain or the star, in which every node other than the LLM Aggregator is a Direct Solver and $F$ aggregates, so that it isolates LLM aggregation against voting on the star and sequential refinement on the chain. \lvl{3} is the role-specialized MAS with the default $V$ on the same graph and the same number of calls, \lvl{3$'$} the cross-validated best of the five role-specialized sets, and \lvl{4} the cross-validated best of the eight graphs. For every effort level and domain we report accuracy, cost per question and the paired difference to \lvl{1}.

\paragraph{Topology lever.}
Each group has eight graphs: the default chain in library order, a shuffled chain, a parallel graph in which every node reports to $F$, a hierarchical graph of two or three fully connected layers, a dense graph with every forward edge, and three random DAGs with edge probability 0.2, 0.5 and 0.8. In half the draws the parallel graph routes through an aggregator role when $V$ contains one, so it is the star only otherwise. Every graph runs on the questions in its group.

\paragraph{Graph construction.}
The shuffled chain orders the roles other than the LLM Aggregator at random. The hierarchical graph orders roles by type (support, producer, critic, aggregator), cuts them into two or three layers at random points and links consecutive layers completely, with the last layer feeding $F$. The dense graph contains every forward edge of a type-ordered sequence. A random DAG draws a random order and keeps each forward edge with probability $p$, and a node left without an out-edge is linked to a random later node, so that every node reaches $F$.

\paragraph{Role lever.}
The role lever fixes two shapes, the default chain and the star in which every node reports to $F$, and varies six role sets per group. They are the default $V$, a homogeneous set in which every node other than the LLM Aggregator carries the Direct Solver prompt, and four sets drawn uniformly from the valid ones. \lvl{2} averages the homogeneous chain and star. \lvl{3} averages the default chain and parallel graph of the topology experiment, which need not be a star. \lvl{3$'$} averages the cross-validated best specialized set on each fixed shape. At a fixed shape, the contrast role-specialized $-$ homogeneous isolates the prompt lever with the same number of calls and comparable tokens. A \emph{direct answering source} is a node whose output ends with a final answer and reaches the LLM Aggregator, which holds for the producer and aggregator roles and for every Direct Solver. On the star every node reports to $F$, so the number of answering sources equals the number of candidate answers that $F$ reads. At equal calls a role-specialized set has on average fewer answering sources than the homogeneous set, and Section~\ref{sec:supp-roles} matches them.

\paragraph{Compute matching and cost.}
Within a group, configurations are matched in calls and approximately in tokens (median ratio 1.2$\times$ across graphs on mathematics at low effort). \lvl{1} uses $k=n$ calls. A vote matched to the structure's tokens instead of its calls, with at most the eight samples of a question (four at high effort), scores $-1.7$ to $+0.5$ points from the call-matched vote over the twelve combinations of task and effort of gpt-5-nano. Across effort levels cost is the controlled variable itself. The text compares only points of similar ($\pm15\%$) or lower cost. Cost is the standard-tier list price of input, cached-input and output tokens, with reasoning tokens billed as output: for gpt-5-nano \$0.05 per million input tokens, \$0.005 per million cached input tokens and \$0.40 per million output tokens; for gpt-6-luna \$0.10 and \$0.50 per million input and output tokens; and for gpt-4.1-nano \$0.10 and \$0.40. gpt-oss-20b runs on our own GPUs, so for it we report tokens.

\subsection{Statistical analysis}\label{sec:supp-stats}

\paragraph{Statistical model.}
For each (context, $n$, effort, lever) unit, $y_{sqr}=\mu+a_s+b_q+(ab)_{sq}+e_{sqr}$, where $s$ is a graph or a role set, $q$ one of $n_q$ questions and $r$ a repeat. The repeated cells give $\widehat{\mathrm{var}}_e$. With $V_{\mathrm{obs}}$ the variance (ddof\,1) of question-centered structure means and $h$ the mean over cells of one over the number of runs, $\E[V_{\mathrm{obs}}]=\mathrm{var}_a+(\mathrm{var}_{ab}+h\,\mathrm{var}_e)/n_q$. Matched-question mean squared differences give $2\mathrm{var}_e$ for same-structure repeats and $2(\mathrm{var}_a+\mathrm{var}_{ab}+\mathrm{var}_e)$ across structures, hence $T=\mathrm{var}_a+\mathrm{var}_{ab}$ and the closed forms
\begin{equation}
\widehat{\mathrm{var}}_{ab}=\frac{T-V_{\mathrm{obs}}+h\,\widehat{\mathrm{var}}_e/n_q}{1-1/n_q},\qquad
\widehat{\mathrm{var}}_a=T-\widehat{\mathrm{var}}_{ab}.
\end{equation}
We report $\sqrt{\widehat{\mathrm{var}}_a}$ in accuracy points as the between-structure standard deviation, with a permutation test of structure effects and the cross-validated best against the default (16/16 question splits, 50 draws). Ladder differences use a bootstrap of question and size pairs within contexts, and trends across effort levels a group-level paired bootstrap that resamples each group jointly across levels. The full design has 286 mathematics, 256 code and 128 multi-hop questions, giving 572, 512 and 256 pairs. At medium effort \lvl{2} and \lvl{3$'$} use 256 pairs per task. At high effort we use 128 per task, all at $n=4$. Intervals on the between-structure SDs are over groups, with the SDs floored at zero, and intervals on the role contrast are over questions. The success probability $p_q$ is estimated from the single-agent resamples, with unbiased corrections for $\Pol$ and pass@$k$ (Section~\ref{sec:supp-proofs}).

\paragraph{Tests.}
Mathematics and code each carry three tests, six in all, Holm-corrected at $\alpha=0.05$. The first establishes non-superiority of the default roles at medium effort if a one-sided bootstrap test rejects $\lvl{3}-\lvl{1}\ge+3$ points. The second and third test that the role contrast and the between-graph variance shrink from minimal to medium effort, by a difference-in-differences and by $\varhat{a}{topo}(\text{minimal})-\varhat{a}{topo}(\text{medium})>0$. The role hypothesis, motivated by Proposition~3.4, predicts that the role contrast vanishes as effort rises, whatever its sign at low effort. The one-sided difference-in-differences $\Delta_{\text{role}}(\text{minimal})-\Delta_{\text{role}}(\text{medium})>0$ of the Holm family encodes this prediction for a non-negative minimal-effort contrast. Outside the family we add a sign-free test, that $|\Delta_{\text{role}}|$ is larger at minimal than at medium effort, together with equivalence of the medium- and high-effort contrasts within $\pm3$ points. The mechanism quantities and the saturation of the compute rung are reported as estimates with intervals.

\paragraph{Questions shared across graph sizes.}
The ladder bootstrap resamples (context, size, question) units within each context, so a question enters once at each of its two graph sizes. A question-clustered bootstrap that draws questions within each context and carries both sizes of a drawn question (4,000 draws) widens the standard errors of the medium-effort contrasts \lvl{3}$-$\lvl{1} by factors of 1.20 on mathematics and 1.18 on code. Their one-sided 95\% upper bounds move from $-0.2$ and $+0.2$ to $0.0$ and $+0.6$ points, against the margin of 3 points, and the verdict of each of the six tests is unchanged; the between-graph variance test, resampled by context, has Holm $p=0.007$ on mathematics. The gains at minimal effort keep intervals above zero under clustering, $+9.2$ points ($3.0$ to $15.3$) for \lvl{2} on question answering and $+3.0$ ($0.3$ to $5.9$) for the homogeneous star on mathematics, as does gpt-6-luna without reasoning on mathematics, $+9.8$ ($4.6$ to $15.2$). Nine contrasts whose intervals exclude zero in \mainobj{Table}{tab:ladder}{2} contain it under clustering. For gpt-5-nano these are \lvl{2} on mathematics at medium effort ($-2.4$, $-5.1$ to $+0.1$) and, at low effort, \lvl{4} on code ($-2.7$, $-5.4$ to $0.0$) and \lvl{3} on question answering ($-3.1$, $-6.8$ to $+0.3$). For gpt-6-luna they are \lvl{2} on mathematics ($+2.4$, $-0.5$ to $+5.3$) and \lvl{4} on code ($+3.0$, $-0.5$ to $+6.6$) at low effort, and \lvl{3} ($-3.6$, $-7.7$ to $+0.3$) and \lvl{3$'$} ($-3.9$, $-8.1$ to $+0.1$) on question answering without reasoning. For gpt-4.1-nano they are \lvl{3$'$} ($-3.3$, $-7.1$ to $+0.3$) and \lvl{4} ($-3.5$, $-7.8$ to $+0.8$) on question answering. Over all contrasts with shared questions the standard errors grow by factors of 0.93 to 1.34. High effort, and gpt-oss-20b at medium and high effort, run at one size and have no shared questions.

\paragraph{Power.}
With $\mathrm{var}_e\approx0.03$--$0.10$ per cell, the noise floor on $\varhat{a}{}$ is $h\,\mathrm{var}_e/n_q\approx0.001$--$0.002$. The design detects a between-graph SD of about 4 points at one effort level, a change of about 3 points between levels and a change in the role contrast of about 4 points. It estimates a ladder contrast on the full design with a standard error of 0.7--1.3 points, and of about 2 points on the four-context subset at high effort. It detects the interaction term $\mathrm{var}_{ab}$ from an SD of about 8 points.

\FloatBarrier
\section{Additional results}\label{sec:supp-results}

\subsection{Benefit ladder and structural levers}\label{sec:supp-ladder}

\begin{figure*}[t]
\centering
\includegraphics[width=\textwidth]{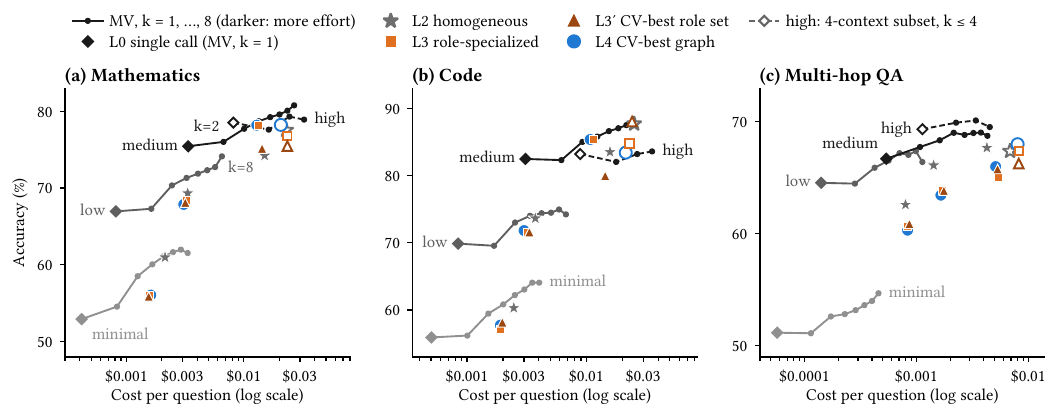}
\caption{\textbf{At matched cost the structures sit on or below majority voting of their own effort, except on question answering at minimal and on code at high effort, and more effort buys more than more samples or structure.} Accuracy against cost per question (log scale), gpt-5-nano. Lines: majority voting (MV) over $k=1$--8 samples per effort (code: plurality over public-example outputs), starting at the single call \lvl{0}; marks: rungs \lvl{2}, \lvl{3}, \lvl{3$'$} and \lvl{4} of that effort, with chain and star averaged. In (a), two medium-effort samples beat eight low-effort ones. High effort (dashed, open) uses a four-context subset, $k\le4$; medium \lvl{2} and \lvl{3$'$} use 256 questions. \mainobj{Figure}{fig:funnel}{2} draws the paired intervals, and Table~2 marks those that exclude zero.}
\Description{Three panels (mathematics, code, multi-hop QA) of accuracy against cost per question on a log axis. Each panel has one majority-voting curve per effort level, darker for higher effort, with the structural rungs of that effort drawn as marks near the curve.}
\label{fig:ladder-cost}
\end{figure*}

\paragraph{Accuracy against cost.}
Figure~\ref{fig:ladder-cost} draws the benefit ladder of Section~4.1 against cost per question. At low effort no MAS configuration lies on the accuracy--cost frontier of mathematics or question answering, which holds only single calls and majority voting; on code the homogeneous chain is on it, 0.2 points above three samples at 16\% higher cost. At medium effort the role-specialized star and \lvl{4} touch the frontier in both domains, at most a point above the majority-voting curve. At matched cost the structural rungs sit on or below the majority-voting curve of their own effort level, except in the two cases of \mainobj{Section}{sec:res-ladder}{4.1}, question answering at minimal effort, where they cost more than eight samples and score higher, and code at high effort. At low effort four samples reach 71.3\% on mathematics, against 68.4\% for the role-specialized MAS at the same \$0.0033 per question. Raising effort moves accuracy more than adding samples or structure. On mathematics two medium-effort samples (76.0\% at \$0.0067 per question) beat eight low-effort samples (74.1\% at \$0.0065).

\paragraph{Structural levers.}
Table~\ref{tab:levers} lists the values that Figure~3 and \mainobj{Section}{sec:res-ladder}{4.1} draw on, including question answering.

\begin{table}[tb]
\caption{\textbf{Structural variance falls with effort on mathematics and stays small elsewhere.} Between-structure SD net of noise in points (95\% upper bound), permutation $p$, cross-validated best minus default and the role contrast (specialized $-$ homogeneous), in points. Intervals are in \mainobj{Figure}{fig:levers}{3}.}
\label{tab:levers}
\small
\setlength{\tabcolsep}{3pt}
\begin{tabular}{lcccc}\toprule
Quantity & minimal & low & medium & high \\ \midrule
graph SD, M & 4.5 (5.8) & 2.2 (3.3) & 1.3 (2.2) & 1.5 (2.6) \\
graph SD, C & 2.6 (4.7) & 1.5 (3.0) & 0.0 (2.1) & 0.0 (0.0) \\
graph SD, Q & 3.0 (4.2) & 0.6 (2.3) & 0.0 (1.7) & 1.8 (2.2) \\
\addlinespace[3pt]
graph perm.\ $p$, M & 0.001 & 0.017 & 0.14 & 0.18 \\
\addlinespace[3pt]
best graph$-$default, M & $+4.1$ & $+1.9$ & $+2.0$ & $+0.9$ \\
best graph$-$default, C & $+3.0$ & $+1.2$ & $+0.5$ & $-0.3$ \\
best graph$-$default, Q & $+1.8$ & $-0.4$ & $+0.9$ & $+1.3$ \\
\addlinespace[3pt]
role-set SD, M & 3.6 (4.7) & 1.1 (2.1) & 1.1 (2.6) & 0.0 (0.9) \\
role-set SD, C & 2.3 (3.5) & 0.0 (0.7) & 1.5 (3.5) & 2.1 (3.1) \\
role-set SD, Q & 0.0 (2.4) & 0.0 (1.5) & 1.7 (2.7) & 1.4 (2.9) \\
\addlinespace[3pt]
role contrast, M & $-4.6$ & $-0.9$ & $+1.6$ & $-1.4$ \\
role contrast, C & $-2.4$ & $-2.2$ & $-3.5$ & $-3.1$ \\
role contrast, Q & $-2.0$ & $-2.2$ & $-2.6$ & $0.0$ \\ \bottomrule
\end{tabular}
\end{table}

\paragraph{Medium effort on the high-effort subset.}
High effort runs on four contexts per domain at $n=4$. Restricting the medium-effort ladder, which runs every question, to the same 128 questions per domain shows how this subset compares with the full design. On it majority voting leaves more headroom, with pass@$n$ minus \lvl{1} at $5.3$ points against $3.8$ on all questions for mathematics and $8.8$ against $8.1$ for code. \lvl{3}$-$\lvl{1} is $+0.1$ points on mathematics ($-2.9$ to $+3.0$) and $-1.2$ on code ($-5.4$ to $+3.2$), with one-sided 95\% upper bounds of $+2.5$ and $+2.6$ points, below the margin of 3 points.

\paragraph{Role contrasts by shape.}
Pooling chains and stars can mask a difference on one shape. We compare the default roles with homogeneous solvers on each shape, averaging the two sizes of a question where both exist and resampling questions within context. Of 24 contrasts (three tasks, four efforts and two shapes), one has a pointwise 95\% interval above zero. On the mathematics star at medium effort the default roles gain $+3.3$ points ($+0.6$ to $+6.5$). Averaging all five specialized sets on this star gives $0.0$ points ($-1.9$ to $+1.9$). Pooling the two shapes for the default set gives $+1.6$ ($-0.6$ to $+4.0$). These exploratory intervals have no correction for multiple comparisons.

\paragraph{One-sided role test.}
The one-sided difference-in-differences of the role contrast, specialized $-$ homogeneous, between minimal and medium effort is not significant in either domain, at $-7.1$ points on mathematics (95\% interval $-12.2$ to $-2.2$) and $-0.6$ on code ($-6.8$ to $+6.0$), Holm $p=1.0$, because the contrast at minimal effort is negative. The sign-free test in \mainobj{Section}{sec:res-ladder}{4.1} instead compares magnitudes on the matched groups.

\subsection{Role prompts with answering sources matched}\label{sec:supp-roles}
Two comparisons hold the number of direct answering sources (Section~\ref{sec:supp-levers}) fixed between role-specialized and homogeneous structures.

\paragraph{Nodes, calls and answering sources matched.}
On the star, each of the four sets of three roles drawn from the producers Direct Solver, Plan Implementer, Alternative-Method Solver and Reviser is compared with the homogeneous set of three Direct Solvers on the same questions, at the four effort levels of gpt-5-nano on mathematics and question answering, on the questions that the main design runs at each effort level. Nodes, calls and answering sources are equal, and only the prompts differ. Table~\ref{tab:roles-matched} gives the difference pooled over the four sets. It lies between $-1.6$ and $+0.9$ points in the eight cells, every 95\% interval contains zero, and every one-sided 95\% upper bound is below 3 points. The 32 contrasts of single role sets range from $-3.4$ to $+3.4$ points; two of their intervals lie above zero and one below.

\begin{table}[tb]
\caption{\textbf{With nodes, calls and answering sources matched, role-specialized and homogeneous stars do not differ.} Accuracy in percent of three different producer roles and of three Direct Solvers, their difference in points with its 95\% interval over questions, and its one-sided 95\% upper bound. gpt-5-nano.}
\label{tab:roles-matched}
\small
\setlength{\tabcolsep}{2.8pt}
\begin{tabular}{llrrlr}\toprule
Task & Effort & Roles & Homog. & Difference & Upper \\ \midrule
Mathematics & minimal & 62.0 & 63.3 & $-1.3$ ($-3.2$ to $+0.6$) & $+0.3$ \\
 & low & 70.1 & 70.6 & $-0.5$ ($-2.1$ to $+1.0$) & $+0.8$ \\
 & medium & 75.2 & 76.8 & $-1.6$ ($-3.4$ to $+0.1$) & $-0.3$ \\
 & high & 78.3 & 77.8 & $+0.5$ ($-1.6$ to $+2.8$) & $+2.4$ \\
\addlinespace[3pt]
Multi-hop QA & minimal & 61.9 & 62.9 & $-0.9$ ($-3.4$ to $+1.6$) & $+1.2$ \\
 & low & 65.6 & 65.6 & $\phantom{+}0.0$ ($-1.8$ to $+2.0$) & $+1.6$ \\
 & medium & 68.2 & 67.3 & $+0.9$ ($-0.4$ to $+2.0$) & $+1.9$ \\
 & high & 66.8 & 67.5 & $-0.7$ ($-2.3$ to $+1.0$) & $+0.8$ \\ \bottomrule
\end{tabular}
\end{table}

\paragraph{Answering sources matched in the main design.}
Every context runs both graph sizes on the same questions, so a seven-node role set with exactly three answering nodes can be compared with the four-node homogeneous star, whose three Direct Solvers are three answering sources. Over the nine combinations of task and effort level from minimal to medium (10 to 26 role sets each), role-specialized minus homogeneous ranges from $-3.4$ to $+1.7$ points, and every 95\% interval, clustered by question, contains zero. At medium effort it is $-0.3$ points on mathematics, $+1.0$ on code and $0.0$ on question answering. The role-specialized graphs make seven calls against four in this comparison. Both comparisons use the star, where every node reports to $F$ and the number of answering sources is the number of candidates that $F$ reads. The role contrast of \mainobj{Figure}{fig:levers}{3} pools the chain and the star.

\subsection{Contest date and difficulty band}\label{sec:supp-strata}

\paragraph{Contest date.}
Thirteen of the 256 code problems come from Codeforces contests that started in June 2024 or later, after the training cutoff of gpt-5-nano; six of them lie in the four-context subset on which high effort runs. Table~\ref{tab:strata} gives, for each rung, its contrast to majority voting on these recent problems minus the contrast on the earlier ones. At minimal, low and medium effort the differences range from $-5.6$ to $+10.1$ points, and every interval contains zero. At high effort the six recent problems carry no structure gain: \lvl{2} and \lvl{3$'$} trail majority voting by 12.5 and 7.8 points on them and lead it by 4.9 and 5.1 points on the 122 earlier questions, so the positive estimate at high effort (\mainobj{Section}{sec:res-ladder}{4.1}) comes from problems released before the cutoff. Of the 24 date differences on the other three models, one has an interval that excludes zero: \lvl{4} of gpt-oss-20b at high effort trails majority voting by 5.6 points on the earlier problems and by 0.3 on the six recent ones.

\paragraph{Difficulty band.}
The Omni-MATH and Codeforces contexts come in two difficulty bands; the two MATH level-5 contexts carry no band and stay out of this split. For gpt-5-nano at minimal and low effort, \lvl{3$'$} and \lvl{4} trail majority voting by 4.0 to 7.7 points more on high-band mathematics than on low-band mathematics. The interval of \lvl{3$'$} at minimal effort reaches zero ($-9.3$ to $+0.1$), and the other three exclude it. From medium effort on every mathematics interval contains zero (differences of at most 2.7 points), and on code only the interval of \lvl{3$'$} at medium effort excludes it ($-4.2$ points). The code gain at high effort sits mainly in the high band (\lvl{3$'$} $+5.7$ against $+0.6$ points), a difference whose interval contains zero. On the other models the band separates most where structure pays or costs the most: gpt-6-luna without reasoning gains 10.2 to 22.1 points over majority voting on low-band mathematics and $-5.0$ to $+3.3$ on the high band, gpt-oss-20b at low effort and gpt-4.1-nano lose more on high-band mathematics, gpt-oss-20b at medium and high effort loses 2.1 to 11.1 points on high-band code and at most 2.4 on the low band, and gpt-4.1-nano loses 10.6 to 16.7 points on low-band code against 2.9 to 4.2 on the high band. Over all models, the intervals of 20 of the 80 band differences exclude zero.

\begin{table}[tb]
\caption{\textbf{Recent code problems carry no structure gain at high effort, and hard mathematics widens the loss to majority voting at low effort.} gpt-5-nano. Difference between two strata of a rung's contrast to majority voting (rung $-$ \lvl{1}), in points; bold: 95\% interval excludes zero. Recent: Codeforces contests from June 2024 on (13 of 256 problems; 6 of 128 on the four-context subset). Band: Omni-MATH (94 high-band and 128 low-band questions; 64 and 32 on the subset) and Codeforces (128 and 128; 96 and 32). Medium-effort \lvl{2} and \lvl{3$'$} and every high-effort rung use the four-context subset. Intervals: question-level bootstrap within each stratum (date) or stratified by context (band).}
\label{tab:strata}
\small
\setlength{\tabcolsep}{4pt}
\begin{tabular}{llrrrr}\toprule
Difference & Effort & \lvl{2} & \lvl{3} & \lvl{3$'$} & \lvl{4} \\ \midrule
Code, & minimal & $+10.1$ & $-2.8$ & $+4.9$ & $+1.9$ \\
recent $-$ earlier & low & $-4.9$ & $-1.7$ & $-5.3$ & $-5.6$ \\
 & medium & $+5.4$ & $+4.7$ & $+1.8$ & $+1.9$ \\
 & high & $\mathbf{-17.4}$ & $-10.0$ & $\mathbf{-12.8}$ & $-14.1$ \\
\addlinespace[3pt]
Mathematics, & minimal & $-1.4$ & $-4.7$ & $-4.8$ & $\mathbf{-7.7}$ \\
high $-$ low band & low & $-0.9$ & $-2.6$ & $\mathbf{-4.2}$ & $\mathbf{-4.0}$ \\
 & medium & $-2.7$ & $-1.8$ & $-2.4$ & $-0.6$ \\
 & high & $-2.3$ & $+0.4$ & $-2.2$ & $+1.1$ \\
\addlinespace[3pt]
Code, & minimal & $+3.4$ & $+2.3$ & $+2.2$ & $+1.5$ \\
high $-$ low band & low & $+0.5$ & $-1.1$ & $+1.6$ & $+0.2$ \\
 & medium & $+2.2$ & $-2.9$ & $\mathbf{-4.2}$ & $-2.6$ \\
 & high & $+4.4$ & $+3.6$ & $+5.1$ & $+3.5$ \\ \bottomrule
\end{tabular}
\end{table}

\begin{table}[tb]
\caption{\textbf{No rung exceeds an oracle over the same samples, and the headroom that majority voting leaves does not predict which structures beat it.} Per model, task and effort: within-question randomness $\hat\Pi$; $H_n$, pass@$n$ minus one call; $R_n$, pass@$n$ minus majority voting (\lvl{1}); \lvl{1} minus one call; the best of \lvl{2}, \lvl{3}, \lvl{3$'$} and \lvl{4} minus \lvl{1} (bold: 95\% interval excludes zero); the largest rung minus pass@$n$. Points except $\hat\Pi$. $^*$A call under a node prompt is more accurate than the baseline call (Section~\ref{sec:supp-routes}). $\hat\Pi$ is measured on the questions of its row.}
\label{tab:screen}
\small
\setlength{\tabcolsep}{2.2pt}
\begin{tabular}{lllrrrrlr}\toprule
Model & Task & Effort & $\hat\Pi$ & $H_n$ & $R_n$ & \lvl{1}$-$\lvl{0} & best$-$\lvl{1} & max$-$pass@$n$ \\ \midrule
5-nano & M & min. & 0.097 & 18.6 & 10.5 & $+8.1$ & \lvl{2} $-0.1$ & $-10.6$ \\
 & M & low & 0.061 & 10.4 & 5.3 & $+5.1$ & \lvl{2} $\mathbf{-2.7}$ & $-8.0$ \\
 & M & med. & 0.043 & 7.8 & 3.8 & $+3.9$ & \lvl{4} $-1.2$ & $-5.0$ \\
 & M & high & 0.038 & 6.6 & 6.2 & $+0.4$ & \lvl{4} $-0.7$ & $-6.9$ \\
 & C & min. & 0.097 & 20.0 & 13.4 & $+6.5$ & \lvl{2} $-2.1$ & $-15.6$ \\
 & C & low & 0.093 & 17.5 & 12.9 & $+4.6$ & \lvl{2} $-0.8$ & $-13.8$ \\
 & C & med. & 0.067 & 12.3 & 8.1 & $+4.2$ & \lvl{2} $+0.1$ & $-8.8$ \\
 & C & high & 0.065 & 11.3 & 10.9 & $+0.4$ & \lvl{3$'$} $+4.5$ & $-6.5$ \\
 & Q & min. & 0.044 & 8.3 & 6.1 & $+2.2$ & \lvl{2} $\mathbf{+9.2}$$^*$ & $+3.1$ \\
 & Q & low & 0.044 & 9.1 & 6.7 & $+2.4$ & \lvl{2} $-0.8$ & $-7.6$ \\
 & Q & med. & 0.043 & 7.9 & 5.5 & $+2.3$ & \lvl{2} $-1.4$ & $-6.9$ \\
 & Q & high & 0.042 & 7.2 & 7.0 & $+0.2$ & \lvl{4} $-1.5$ & $-8.6$ \\
\addlinespace[3pt]
oss-20b & M & low & 0.107 & 22.9 & 14.6 & $+8.3$ & \lvl{2} $-2.7$ & $-17.3$ \\
 & M & med. & 0.076 & 11.7 & 5.5 & $+6.1$ & \lvl{2} $\mathbf{-4.7}$ & $-10.3$ \\
 & M & high & 0.057 & 8.6 & 3.9 & $+4.7$ & \lvl{3} $-3.1$ & $-7.0$ \\
 & C & low & 0.124 & 25.6 & 17.8 & $+7.8$ & \lvl{4} $-2.6$ & $-20.4$ \\
 & C & med. & 0.122 & 19.8 & 11.7 & $+8.0$ & \lvl{2} $-2.0$ & $-13.7$ \\
 & C & high & 0.081 & 10.9 & 3.1 & $+7.8$ & \lvl{2} $-1.6$ & $-4.7$ \\
 & Q & low & 0.057 & 11.4 & 7.8 & $+3.6$ & \lvl{3$'$} $\mathbf{-3.5}$ & $-11.2$ \\
 & Q & med. & 0.053 & 9.2 & 6.7 & $+2.5$ & \lvl{2} $-2.6$ & $-9.3$ \\
 & Q & high & 0.044 & 8.2 & 5.5 & $+2.7$ & \lvl{2} $-2.0$ & $-7.4$ \\
\addlinespace[3pt]
6-luna & M & none & 0.088 & 20.3 & 13.9 & $+6.5$ & \lvl{2} $\mathbf{+9.8}$ & $-4.2$ \\
 & M & low & 0.072 & 11.9 & 6.1 & $+5.9$ & \lvl{2} $\mathbf{+2.4}$ & $-3.7$ \\
 & C & none & 0.157 & 28.6 & 15.6 & $+13.0$ & \lvl{4} $-1.4$ & $-16.8$ \\
 & C & low & 0.120 & 20.3 & 10.8 & $+9.5$ & \lvl{2} $\mathbf{+4.2}$ & $-6.6$ \\
 & Q & none & 0.076 & 15.3 & 11.8 & $+3.6$ & \lvl{2} $+0.0$ & $-11.7$ \\
 & Q & low & 0.033 & 6.8 & 5.7 & $+1.0$ & \lvl{2} $-0.5$ & $-6.3$ \\
\addlinespace[3pt]
4.1-nano & M & none & 0.084 & 18.3 & 12.7 & $+5.5$ & \lvl{2} $\mathbf{-4.2}$ & $-17.0$ \\
 & C & none & 0.075 & 16.4 & 11.7 & $+4.8$ & \lvl{3} $\mathbf{-5.3}$ & $-17.0$ \\
 & Q & none & 0.064 & 12.3 & 9.2 & $+3.1$ & \lvl{2} $-0.9$ & $-10.1$ \\
\bottomrule
\end{tabular}
\end{table}

\subsection{Other models}\label{sec:supp-models}
\mainobj{Table}{tab:ladder}{2} gives the ladder of every model.
On gpt-oss-20b no rung reliably beats majority voting at any effort level in any of the three domains. On mathematics and code the non-superiority test holds at medium effort (Holm $p=0.003$ for both), and the between-graph SD falls from 3.8 and 3.3 points at low effort to zero at medium and at high effort. gpt-oss-20b gains 4.7 to 8.3 points from majority voting at every effort level there, where gpt-5-nano gains 0.4 points at high effort, and its structures stay below majority voting. Its default role set differs from the homogeneous MAS by $0.0$, $-2.5$ and $+0.2$ points on mathematics at low, medium and high effort and by $-1.9$, $-3.9$ and $-3.5$ on code, where the interval at high effort excludes zero ($-6.5$ to $-0.6$). On code a few percent of its single calls end empty after the model opens a tool call outside the harness. Counted as missing, they lower the gain of majority voting at high effort from 7.8 to 2.1 points, and no rung beats majority voting under either count (Section~\ref{sec:supp-cost}). On question answering its rungs lie between $-8.7$ and $-2.0$ points from majority voting over the three effort levels, where majority voting adds 3.6, 2.5 and 2.7 points over one call at low, medium and high effort. The default role set trails the homogeneous MAS there by 5.1 points at medium effort ($0.6$ to $9.6$) and 5.3 at high effort ($2.0$ to $8.6$), and the estimated between-graph SD is zero at every effort level.

The mechanism of the paper carries over to this model. Effort removes the within-question randomness that structure needs: from low to high effort $\ln\Pi$ changes by $-0.63$ on mathematics ($-1.07$ to $-0.26$) and by $-0.43$ on code ($-0.77$ to $-0.12$). The regimes of \mainobj{Section}{sec:res-regimes}{4.2} repeat on code, where the ceiling term carries the fall ($-0.68$, $-0.96$ to $-0.44$) and $\rho$ falls from 0.50 to 0.36, and on question answering, where $\rho$ is 0.76 at low effort already and $\ln\Pi$ changes by $-0.26$ ($-0.67$ to $+0.10$). On mathematics the fall takes the other route of \maineq{eq:pidecomp}{2}. Accuracy rises from 51\% to 82\% and the ceiling term carries the fall ($-0.53$, $-0.81$ to $-0.32$), while the polarization term, $-0.43$ for gpt-5-nano on the same questions ($-0.93$ to $-0.01$), is $-0.10$ here ($-0.51$ to $+0.25$). Either route leaves structure less to select from, and $\Pi$ is measured at each new setting (\mainobj{Section}{sec:transfer}{5}), so the procedure does not depend on which one a model takes.

With reasoning off, gpt-6-luna gains from structure on mathematics: homogeneous aggregation adds 9.8 points over majority voting and the best graph 6.5. With low effort the role-specialized MAS and the best graph come within 2 points of majority voting on mathematics, and homogeneous aggregation keeps a small gain in both domains (2.4 points on mathematics, 4.2 on code). On code no rung beats majority voting without reasoning, where majority voting already adds 13 points over one call. gpt-4.1-nano, a model without reasoning, loses 4 to 7 points with every rung in both domains. Structure therefore pays most on mathematics for a capable worker with its reasoning switched off, for which the graph partly substitutes; once that worker reasons, the gain shrinks to a few points of homogeneous aggregation, and a weaker model without reasoning (gpt-4.1-nano) loses accuracy with every rung. On question answering no rung of gpt-6-luna beats majority voting: its rungs lie between $-3.9$ and $0.0$ points from it with reasoning off and between $-3.8$ and $-0.5$ with low effort, where majority voting adds 3.6 and 1.0 points over one call. The rungs of gpt-4.1-nano lie between $-3.5$ and $-0.9$ points from it, and majority voting adds 3.1 points over one call. Neither worker without reasoning repeats the gain of gpt-5-nano at minimal effort, which belongs to the node prompt (\mainobj{Section}{sec:res-ladder}{4.1}), so on question answering structure beats majority voting on none of the three other models.

\subsection{Checks of the bounds of Section 3}\label{sec:supp-bounds}

\begin{figure*}[t]
\centering
\includegraphics[width=\textwidth]{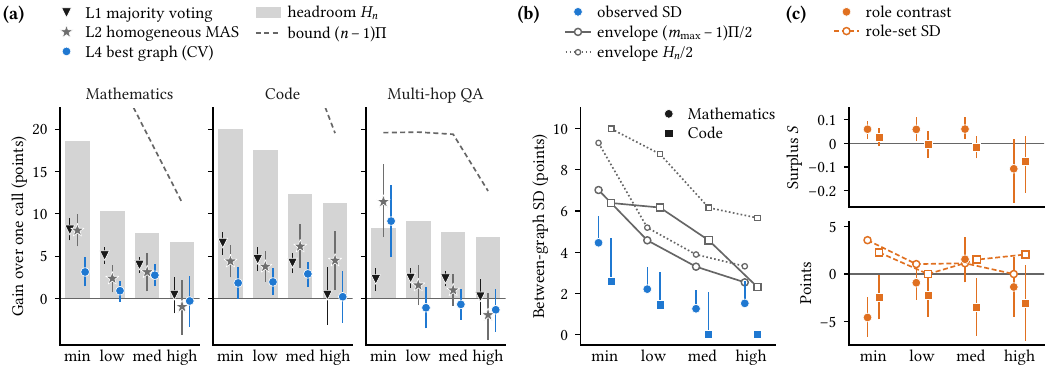}
\caption{\textbf{Selection gains generally shrink with the headroom. At minimal effort on multi-hop QA, changing the prompt can outperform selection from the baseline samples (Section~\ref{sec:supp-routes}).} (a) Gains of \lvl{1}, \lvl{2} and \lvl{4} over one call (95\% intervals) against the headroom $H_n$ (bars; an oracle over the $n$ majority-voting samples) and $(n-1)\Pi$ (dashed). (b) Between-graph SD with its one-sided 95\% bound against the envelopes $(m_{\max}-1)\Pi/2$ and $H_n/2$. (c) Role disagreement surplus $S$ (top); role contrast and role-set SD (bottom). (b, c) mathematics and code.}
\Description{Panel (a): three small plots, one per domain, of rung gains over one call against the selection headroom across effort levels; gains stay below the bars except multi-hop QA at minimal effort. Panel (b): between-graph standard deviation below its two envelopes. Panel (c): role surplus near zero above, role contrast and role-set SD below.}
\label{fig:mech}
\end{figure*}

\paragraph{Mechanism.}
Figure~\ref{fig:mech} draws the checks of \mainobj{Section}{sec:res-mech}{4.3}: the gains of \lvl{1}, \lvl{2} and \lvl{4} over one call against the selection headroom of Proposition~3.1, the between-graph SD against the envelopes of Proposition~3.3, and the role surplus of Proposition~3.4.

\begin{table}[tb]
\caption{\textbf{When every upstream answer is wrong, the LLM Aggregator is right far less often than an independent derivation.} Runs of gpt-5-nano in which all answering in-neighbors of the LLM Aggregator are wrong, its accuracy on them and the accuracy of an independent derivation of the same questions, in percent, and their difference in points with its 95\% interval. The runs cover 46 to 251 questions per row.}
\label{tab:rederive}
\small
\setlength{\tabcolsep}{2.8pt}
\begin{tabular}{llrrrl}\toprule
Task & Effort & Runs & Aggr. & Indep. & Difference \\ \midrule
Mathematics & minimal & 5,650 & 5.4 & 17.5 & $-12.1$ ($-14.6$ to $-9.9$) \\
 & low & 3,693 & 4.2 & 14.7 & $-10.5$ ($-13.0$ to $-8.3$) \\
 & medium & 1,860 & 4.3 & 13.0 & $-8.7$ ($-12.0$ to $-5.9$) \\
 & high & 548 & 2.0 & 13.1 & $-11.1$ ($-16.8$ to $-6.9$) \\
\addlinespace[3pt]
Multi-hop QA & minimal & 2,130 & 2.5 & 16.7 & $-14.3$ ($-19.1$ to $-10.3$) \\
 & low & 1,818 & 2.1 & 13.3 & $-11.2$ ($-15.7$ to $-7.6$) \\
 & medium & 1,713 & 2.6 & 14.4 & $-11.8$ ($-16.0$ to $-8.6$) \\
 & high & 838 & 1.9 & 11.0 & $-9.1$ ($-13.8$ to $-5.6$) \\ \bottomrule
\end{tabular}
\end{table}

\paragraph{The selection bound across models.}
Table~\ref{tab:screen} extends the check of Proposition~3.1 to every model, task and effort level in \mainobj{Table}{tab:ladder}{2}. $\hat\Pi$, $H_n$ (pass@$n$ minus one call) and the headroom that majority voting leaves (pass@$n$ minus \lvl{1}, the cap of \mainobj{Table}{tab:ladder}{2}) come from the single-agent samples that majority voting is computed from, so they cost no extra calls. %
No rung exceeds pass@$n$ beyond its 95\% interval; multi-hop QA at minimal effort exceeds it by 3.1 points in point estimate. The high-effort rows of gpt-5-nano and every row of the other models use the four-context subset on which their rungs ran, so their $\hat\Pi$ differs from the all-question values of \mainobj{Section}{sec:res-regimes}{4.2}, $0.038$ against $0.031$ on mathematics and $0.065$ against $0.052$ on code at high effort. On all questions the change of $\ln\Pi$ from minimal to high effort is $-1.16$ on mathematics, $-0.62$ on code and $-0.03$ on question answering, with polarization terms of $-0.69$, $+0.16$ and $+0.13$ and ceiling terms of $-0.46$, $-0.79$ and $-0.16$. On the subset it splits in the same way, with $-1.01$ on mathematics, of which $-0.61$ is polarization, and $-0.50$ on code, with a polarization term of $+0.07$ and a ceiling term of $-0.57$. Across the 29 other combinations, $\hat\Pi$ ranks the gain of majority voting over one call (Spearman $r=0.88$) and $H_n$ does as well ($r=0.81$), while neither ranks the gain of the best structure over majority voting ($r=-0.03$ and $-0.01$). $\hat\Pi$ from the first two samples of each question ranks the 30 combinations as the full estimate does ($r=0.93$, largest difference 0.021). The headroom that majority voting leaves is at least 3.1 points in every combination, so a threshold of 3 points on it would rule out no combination.

\begin{table*}[t]
\caption{\textbf{A MAS built to generate a new answer trails majority voting from low effort on.} Accuracy in percent of partition-and-merge (PM) and of majority voting over four single calls (MV), and PM minus three votes in points with 95\% intervals over questions: MV at equal calls, MV at equal cost, and the scaffolded vote. gpt-5-nano.}
\label{tab:generate}
\small
\begin{tabular}{llrrlll}\toprule
Task & Effort & PM & MV & PM $-$ MV, equal calls & PM $-$ MV, equal cost & PM $-$ scaffolded vote \\ \midrule
Mathematics & minimal & 23.0 & 55.6 & $-32.6$ ($-39.8$ to $-25.6$) & $-25.6$ ($-31.2$ to $-19.8$) & $-22.3$ ($-29.7$ to $-15.2$) \\
 & low & 55.1 & 67.1 & $-12.1$ ($-16.9$ to $-7.2$) & $-6.8$ ($-11.3$ to $-2.4$) & $-8.2$ ($-14.1$ to $-2.3$) \\
 & medium & 66.4 & 75.5 & $-9.1$ ($-14.1$ to $-4.3$) & $-5.3$ ($-9.5$ to $-1.0$) & $-11.7$ ($-16.8$ to $-7.0$) \\
 & high & 70.7 & 78.9 & $-8.2$ ($-13.3$ to $-3.5$) & $-7.0$ ($-11.5$ to $-3.1$) & $-5.9$ ($-10.5$ to $-1.6$) \\
\addlinespace[3pt]
Multi-hop QA & minimal & 53.5 & 52.8 & $+0.7$ ($-5.4$ to $+7.1$) & $-1.2$ ($-7.4$ to $+5.3$) & $-7.0$ ($-11.3$ to $-2.5$) \\
 & low & 62.5 & 66.5 & $-4.0$ ($-7.7$ to $-1.0$) & $-3.9$ ($-8.0$ to $-0.2$) & $-2.8$ ($-6.0$ to $+0.3$) \\
 & medium & 63.9 & 69.0 & $-5.2$ ($-8.8$ to $-1.8$) & $-5.1$ ($-9.0$ to $-1.5$) & $-2.9$ ($-5.9$ to $-0.1$) \\
 & high & 64.3 & 69.5 & $-5.3$ ($-9.8$ to $-1.0$) & $-5.3$ ($-9.8$ to $-1.0$) & $-1.4$ ($-5.7$ to $+2.9$) \\ \bottomrule
\end{tabular}
\end{table*}

\subsection{Selection, re-derivation and generation}\label{sec:supp-routes}

\paragraph{What the LLM Aggregator does with its inputs.}
A node that receives upstream answers can select one of them, re-derive the answer independently, or derive it from upstream content (\mainobj{Section}{sec:theory}{3}). The independent re-derivation test of Section~\ref{sec:supp-proofs} separates the three on the runs of the main design. For every run in which all answering in-neighbors of the LLM Aggregator are wrong, Table~\ref{tab:rederive} compares its accuracy with that of an independent derivation of the same question, measured as the accuracy of a Direct Solver without upstream input in the other runs of that question. An aggregator that re-derived independently would match this value, and one that built on upstream content would exceed it. The LLM Aggregator falls 9 to 14 points below it at every effort level on both tasks, so the upstream answers anchor it. On question answering its answer equals the answer of one of its answering in-neighbors in $94.1$, $95.7$, $96.6$ and $97.2\%$ of runs from minimal to high effort, and correct answers from outside the candidate set contribute $1.0$, $0.8$, $0.9$ and $0.7$ points of accuracy. On mathematics, correct answers given when every candidate is wrong contribute $2.4$, $1.3$, $1.0$ and $0.4$ points.

\paragraph{The node prompt at minimal effort.}
On question answering at minimal effort the structures exceed majority voting and, in point estimate, the oracle over its samples. One call under the LLM Aggregator's prompt, with no upstream input, scores $60.8\%$ there, $9.6$ points above the single call ($4.5$ to $15.0$), and a single call prompted to split the question, answer its parts and compose the answer gains $5.8$ points ($0.4$ to $11.3$). From low effort on neither prompt gains over the single call, with differences of $-1.3$, $-2.9$ and $-2.1$ points for the LLM Aggregator's prompt and $-1.6$, $-2.8$ and $-5.5$ for the three-step prompt at low, medium and high effort. The gain of structure on question answering at minimal effort is therefore a gain of the node prompts over the single-call prompt, obtained without any exchange between nodes.

\paragraph{Structures built to generate.}
The partition-and-merge MAS has four nodes: a Decomposer, one node that answers only the first sub-question, one that answers the remaining ones, and the LLM Aggregator, which composes a final answer that no upstream node states. It runs on the 128 question-answering questions and on the 128 mathematics questions of the four-context subset at the four effort levels of gpt-5-nano (Table~\ref{tab:generate}). The scaffolded vote is majority voting over four single calls that follow the same three steps, and the cost-matched vote uses as many single calls as one partition-and-merge run costs, up to the eight samples of a question (four at high effort). From low effort on, partition-and-merge is below majority voting at equal calls and at equal cost in every cell, with intervals below zero. It is also below the scaffolded vote in every cell in point estimate, with intervals below zero in four of the six. A two-round debate on question answering, three Direct Solvers that read three Direct Solvers before the LLM Aggregator ($n=7$), differs from majority voting over seven calls by $+11.2$ points at minimal effort ($4.4$ to $18.4$), where the node prompt gains, and by $-0.6$ ($-4.1$ to $+2.7$), $+1.3$ ($-2.2$ to $+4.7$) and $-4.1$ ($-8.7$ to $+0.3$) points at low, medium and high effort.

\begin{table*}[t]
\caption{\textbf{Neither AFlow workflow gains three points over voting at matched calls.} Multi-hop QA with gpt-5-nano at medium effort. Calls are averages per question. Accuracy is in percent. Each difference is the selected workflow's accuracy minus the row's accuracy in percentage points, with a paired 95\% interval. For a workflow averaging $c$ calls, the votes use $\lfloor c\rfloor$ calls (2 and 7).}
\label{tab:aflow}
\small
\begin{tabular}{lrrrrrr}\toprule
 & \multicolumn{3}{c}{First search ($n=253$)} & \multicolumn{3}{c}{Second search ($n=251$)} \\ \cmidrule(lr){2-4}\cmidrule(lr){5-7}
Method & Calls & Accuracy & Difference (95\% CI) & Calls & Accuracy & Difference (95\% CI) \\ \midrule
Selected workflow & 2.12 & 67.2 & -- & 7.00 & 68.3 & -- \\
One-call start & 1 & 29.9 & $+37.3$ ($+33.0$ to $+41.6$) & 1 & 31.4 & $+36.9$ ($+33.0$ to $+40.9$) \\
\addlinespace[3pt]
\multicolumn{7}{l}{\textit{Votes at equal calls}} \\
Single-agent prompt & 2 & 67.5 & $-0.3$ ($-2.7$ to $+2.0$) & 7 & 69.1 & $-0.8$ ($-3.8$ to $+2.2$) \\
Workflow answering prompts & 2 & 68.3 & $-1.1$ ($-3.4$ to $+1.1$) & 7 & 69.0 & $-0.7$ ($-3.0$ to $+1.7$) \\
Final prompt & 2 & 67.5 & $-0.3$ ($-2.6$ to $+2.0$) & 7 & 68.1 & $+0.2$ ($-1.8$ to $+2.4$) \\
\addlinespace[3pt]
\multicolumn{7}{l}{\textit{Votes at equal cost}} \\
Single-agent prompt & 2 & 67.5 & $-0.3$ ($-2.7$ to $+2.0$) & 4 & 68.3 & $0.0$ ($-3.0$ to $+3.0$) \\
Workflow answering prompts & 4 & 69.0 & $-1.8$ ($-4.2$ to $+0.4$) & 7 & 69.0 & $-0.7$ ($-3.0$ to $+1.7$) \\
Final prompt & 3 & 68.4 & $-1.2$ ($-3.6$ to $+1.1$) & 5 & 67.8 & $+0.5$ ($-1.4$ to $+2.6$) \\ \bottomrule
\end{tabular}
\end{table*}

\subsection{An automatic designer}\label{sec:supp-aflow}
AFlow~\cite{zhang2024aflow} searches over workflows written as code, so it can change the prompts, the number of calls and the control flow between them, a larger space than the graphs and role sets of \mainobj{Section}{sec:res-ladder}{4.1}. We adapt AFlow's public implementation for two searches on multi-hop QA. The worker is gpt-5-nano at medium effort and the optimizer is gpt-6.3-astra at high effort. The two searches use different random seeds. We designated the first as primary before testing either workflow. A search starts from a workflow of one call. In each round the optimizer rewrites one of the best workflows so far, and the new workflow is scored in five passes over 200 questions, 50 per context, that appear in no other experiment. Workflows are built from AFlow's own operators for this task, none of which calls a tool. The operators do not request a written chain of thought. A search ends after 20 rewrites, or earlier when the mean of its three best scores has not changed for five rounds, and the workflow with the highest mean score is selected. The first search made 19 rewrites and the second 20. The selected workflow and the one-call start then run eight times on each of 256 test questions, the 128 questions of the main design and 128 new ones.

For a workflow averaging $c$ calls per question, each vote uses $k=\lfloor c\rfloor$ calls. The first vote repeats the single-agent prompt of the main design. The second uses the workflow's own prompts for answering from the question alone. The third repeats its last answering call with the earlier replies left out. We use the first two votes for the prespecified test and report the third as a diagnostic. On 229 of the 256 questions the workflow of the first search has no call that answers from the question alone, and the second vote takes the samples of the third there. Within each search we drop a question from every comparison if a content filter blocks any sample. This excludes 3 questions in the first search and 5 in the second. We bootstrap paired differences over questions within each context (Table~\ref{tab:aflow}).

The first search selects a workflow of 2.1 calls per question. On most questions one call extracts evidence from the passages and a second answers from it, and a few questions get a further answer or a check. The second search selects a workflow of 7 calls. It generates two answers directly and one from extracted evidence, then votes, verifies the winner and edits its wording. The two workflows score $67.2\%$ and $68.3\%$, against $67.5\%$ and $69.1\%$ for the first vote and $68.3\%$ and $69.0\%$ for the second. The four differences lie between $-1.1$ and $-0.3$ points, with one-sided 95\% upper bounds of at most $+1.8$, so a gain of 3 points is ruled out in both searches. With the calls of the first workflow rounded up to three, its differences from the two votes are $-1.2$ and $-1.6$ points.

The one-call start, which sets no format for the answer, scores $29.9\%$ and $31.4\%$ in the two test runs. One call with the selected workflow's own answering prompts scores $68.2\%$ and $66.9\%$. Thus a change of prompt alone recovers most of the 37-point gain over the start. The workflows cost $2.6$ and $4.9$ times as much per question as one call with the single-agent prompt. The searches execute 20{,}000 and 21{,}000 workflow runs and cost \$23 and \$40. The same budgets buy five votes per question on 8{,}600 and 14{,}900 questions.

\subsection{Transferring the verdict}\label{sec:supp-transfer}

\begin{table}[b]
\caption{\textbf{Pilot verdicts against the full experiment, all budgets.} RMSE of $\hat\Delta$ in points; errors in percent of pilots: all 90 settings, the 76 clear and 14 ambiguous ones (full-experiment interval excludes or contains 3 points), missed positives (11 settings with $\Delta\ge3$) and false positives (79 with $\Delta<3$); mean $\hat p_{\mathrm{fail}}$ in percent.}
\label{tab:transfer-full}
\small
\setlength{\tabcolsep}{2.5pt}
\begin{tabular}{llrrrrrrr}\toprule
$m$ & Pilot & RMSE & Error & Clear & Ambig. & Missed & False & $\hat p_{\mathrm{fail}}$ \\ \midrule
16 & uniform & 5.98 & 18.2 & 14.6 & 37.7 & 35.2 & 15.8 & 15.7 \\
 & split/unanimous & 5.78 & 17.7 & 13.9 & 38.2 & 36.2 & 15.1 & 18.5 \\
 & stratified & 5.65 & 17.3 & 13.4 & 38.4 & 35.1 & 14.8 & 19.4 \\
\addlinespace[3pt]
32 & uniform & 4.02 & 11.6 & 7.5 & 33.8 & 30.6 & 9.0 & 12.6 \\
 & split/unanimous & 3.87 & 10.9 & 6.9 & 32.8 & 30.9 & 8.1 & 12.8 \\
 & stratified & 3.69 & 10.1 & 6.1 & 31.8 & 28.4 & 7.6 & 13.0 \\
\addlinespace[3pt]
64 & uniform & 2.61 & 6.1 & 2.5 & 25.4 & 22.2 & 3.8 & 7.6 \\
 & split/unanimous & 2.44 & 5.6 & 2.1 & 24.8 & 21.6 & 3.4 & 7.0 \\
 & stratified & 2.26 & 4.9 & 1.8 & 21.4 & 18.8 & 2.9 & 6.5 \\
\bottomrule
\end{tabular}
\end{table}

\begin{table}[b]
\caption{\textbf{Against the full experiment, the estimated failure probability is calibrated or conservative from 32 pairs on.} Pilots binned by $\hat p_{\mathrm{fail}}$; each cell gives the mean $\hat p_{\mathrm{fail}}$ / the realized error, in percent.}
\label{tab:transfer-cal}
\small
\setlength{\tabcolsep}{3pt}
\begin{tabular}{llcccc}\toprule
$m$ & Pilot & $<1\%$ & 1--5\% & 5--20\% & 20--50\% \\ \midrule
16 & uniform & 0.3 / 1.6 & 2.6 / 3.6 & 11.6 / 14.5 & 34.4 / 38.0 \\
 & stratified & 0.4 / 1.2 & 2.8 / 3.3 & 11.7 / 8.9 & 34.2 / 31.1 \\
\addlinespace[3pt]
32 & uniform & 0.3 / 0.5 & 2.6 / 2.2 & 11.3 / 9.0 & 34.2 / 32.9 \\
 & stratified & 0.3 / 0.2 & 2.7 / 1.4 & 11.2 / 6.9 & 33.8 / 28.8 \\
\addlinespace[3pt]
64 & uniform & 0.2 / 0.1 & 2.5 / 1.4 & 11.0 / 7.2 & 33.8 / 30.3 \\
 & stratified & 0.1 / 0.0 & 2.5 / 1.0 & 10.9 / 6.3 & 33.8 / 28.9 \\
\bottomrule
\end{tabular}
\end{table}

\begin{table*}[t]
\caption{\textbf{The pairs on which samples disagree carry most of the variance, and fewer of them remain as effort rises.} At $m=32$, by effort level of the setting: share of pairs and of the variance of $s_q-\lvl{1}_q$ in the mixed stratum (graded) and the split stratum (answers only), in percent; RMSE in points and decision error in percent of uniform, split/unanimous and stratified pilots.}
\label{tab:transfer-eff}
\small
\begin{tabular}{lrrrrrrrrrr}\toprule
Effort & Settings & Mixed & Mixed var. & Split & Split var. & RMSE unif. & RMSE split & RMSE strat. & Error unif. & Error strat. \\ \midrule
none & 16 & 50 & 82 & 86 & 96 & 4.74 & 4.75 & 4.39 & 12.8 & 11.9 \\
minimal & 12 & 40 & 71 & 62 & 82 & 5.08 & 4.89 & 4.63 & 13.0 & 11.3 \\
low & 28 & 45 & 88 & 60 & 90 & 3.85 & 3.76 & 3.64 & 12.7 & 12.5 \\
medium & 18 & 36 & 83 & 45 & 82 & 3.33 & 3.17 & 3.09 & 5.3 & 4.2 \\
high & 16 & 20 & 77 & 28 & 74 & 3.59 & 3.20 & 3.05 & 14.6 & 9.9 \\
\bottomrule
\end{tabular}
\end{table*}

\paragraph{Protocol.}
\mainobj{Section}{sec:transfer}{5} uses 90 combinations of model, task, effort and rung with at least 64 question and size pairs. They cover gpt-5-nano on all three tasks and the other models on mathematics and code, except \lvl{3$'$} of gpt-oss-20b at medium and high effort and its \lvl{2} at high effort. Each pair contributes one difference $d_q$. We compare the pilot with the decision $\mathbf 1[\Delta\ge3\text{ points}]$ for the mean $\Delta$ over all pairs ($N=128$ to 572, mean 288). A bootstrap within contexts gives its 95\% interval. Eleven settings meet the threshold.

For each setting and budget we draw 400 pilots without replacement within each pilot. We use the recorded scores, including averages across shapes and cross-validation splits. Strata use the number correct among the $K$ single-agent samples, or their answer classes alone (public example outputs on code). We round each allocation to the nearest integer, cap it at the stratum size and distribute any shortfall by decreasing weight. Rounding can put the total slightly above $m$. Table~\ref{tab:transfer-full} gives every budget, including 16 pairs, and splits the errors into missed positive and false positive verdicts; Table~\ref{tab:transfer-cal} gives the calibration of $\hat p_{\mathrm{fail}}$ and Table~\ref{tab:transfer-eff} the strata by effort level.

\paragraph{Agreement and estimated error.}
With 32 pairs, 11\% of the mean $N$, the stratified pilot reaches the verdict of the full experiment in 90\% of pilots, against 88.4\% for a uniform pilot of the same size, and with 64 pairs in 95\%. About half of the errors fall on the 14 settings whose full-experiment interval contains the threshold. There the verdict itself is uncertain, and the pilot errs in 32\% of pilots at $m=32$, against 6.1\% on the 76 clear settings (1.8\% at $m=64$). Against the verdict of the full experiment, \maineq{eq:pfail}{7} is calibrated or conservative. Stratified pilots that report a failure probability (Table~\ref{tab:transfer-cal}) between 5\% and 20\% (mean 11.2\%) fail in 6.9\% of cases, and those between 20\% and 50\% (mean 33.8\%) in 28.8\%. These rates describe the observed bins. The normal approximation gives no guaranteed upper bound for a new setting.

\paragraph{Stratification pays more as effort rises, as the theory predicts.}
At high effort the mixed stratum holds 20\% of the pairs but 77\% of the variance of $d_q$, and the stratified pilot's RMSE is 15\% below the uniform pilot's (3.1 against 3.6 points at $m=32$), against 5 to 9\% at the lower effort levels (Table~\ref{tab:transfer-eff}). Answer agreement alone recovers nearly half of this gain: the unanimous and split strata, which need no grading, reach an RMSE of 3.87 over all settings, against 4.02 for uniform and 3.69 for graded strata.

\begin{table}[tb]
\caption{\textbf{The pilot finds the gains that a constant rule cannot.} Stratified pilot over the 90 settings: agreement with the verdict of the full experiment, share of the 11 gains found, false alarms on the 79 other settings and balanced accuracy, in percent; gain in accuracy over always using majority voting, in points per setting.}
\label{tab:transfer-rules}
\small
\setlength{\tabcolsep}{3.5pt}
\begin{tabular}{lrrrrr}\toprule
Rule & Agree & Found & False & Bal.\ acc. & Gain \\ \midrule
Always ``no gain'' & 87.8 & 0.0 & 0.0 & 50.0 & $0.00$ \\
Always ``gain'' & 12.2 & 100.0 & 100.0 & 50.0 & $-1.86$ \\
Pilot, 16 pairs & 82.7 & 64.9 & 14.8 & 75.1 & $+0.29$ \\
Pilot, 32 pairs & 89.9 & 71.6 & 7.6 & 82.0 & $+0.51$ \\
Pilot, 64 pairs & 95.1 & 81.2 & 2.9 & 89.1 & $+0.65$ \\
Adopt exactly the gains & 100.0 & 100.0 & 0.0 & 100.0 & $+0.74$ \\ \bottomrule
\end{tabular}
\end{table}

\paragraph{Confirming a gain takes more pairs than ruling one out.}
The stratified pilot misses 28\% of the 11 positive verdicts at $m=32$ and 19\% at $m=64$, against false alarms on 7.6\% and 2.9\% of the negative ones, because most structure gains in our data lie within a few points of the threshold. The strata help least where the node prompt gains. On question answering at minimal effort the all-wrong stratum carries 42 to 48\% of the variance, and the pilot relies on the proportional first stage. Equation~(7) rests on a normal approximation. Against the verdict of the full experiment its failure probability is calibrated or conservative from 32 pairs on (Table~\ref{tab:transfer-cal}).

\paragraph{The pilot against a rule that never adopts structure.}
Only 11 of the 90 settings are gains, so a rule that always answers ``no gain'' agrees with the full experiment in 87.8\% of settings and finds none of them. Table~\ref{tab:transfer-rules} sets the stratified pilot beside this rule, the rule that always adopts, and the ideal that adopts exactly the 11 gains, and adds the accuracy that a designer who acts on the verdict gains over always using majority voting. Both constant rules have a balanced accuracy of 50\%, and their gain is zero or negative. With 32 pairs the pilot finds 72\% of the gains at 8\% false alarms and captures 68\% of the ideal gain, and with 64 pairs 81\% at 3\% and 87\%. When the pilot reports a failure probability below 5\%, which 45\% of the pilots at 32 pairs do, it is wrong in 0.8\% of cases.

\begin{table}[tb]
\caption{\textbf{Agreement and error against three reference decisions.} Stratified pilot with 32 pairs against all pairs, held-out pairs and a second execution (12 settings). Percent of pilots. Reported: mean $\hat p_{\mathrm{fail}}$ with the factor of \maineq{eq:pilot}{6} and with the factor that matches the truth; Obs.: observed error. The all-pairs row uses the pilot draws of this check.}
\label{tab:transfer-fresh}
\small
\setlength{\tabcolsep}{3pt}
\begin{tabular}{lrrrrrrr}\toprule
 & & Never & & & \multicolumn{2}{c}{Reported} & \\ \cmidrule(lr){6-7}
Truth & Agree & adopt & Found & False & Eq.~(6) & match & Obs. \\ \midrule
all pairs & 90.0 & 87.8 & 71.9 & 7.5 & 13.0 & -- & 10.0 \\
held-out pairs & 88.3 & 88.4 & 65.7 & 8.8 & 13.0 & 15.5 & 11.7 \\
second execution & 91.0 & 83.3 & 78.5 & 6.5 & 13.6 & 15.7 & 9.0 \\ \bottomrule
\end{tabular}
\end{table}

\paragraph{Held-out pairs and new executions.}
The validation above draws each pilot from the outcomes that also decide the truth. Two checks vary the reference decision (Table~\ref{tab:transfer-fresh}). In the first, we use the remaining pairs with the same strata and weights. The same question may appear at another size, and pairs may share baseline calls or cross-validation fits. In the second, \lvl{2} and \lvl{3} of gpt-5-nano are executed a second time, for question answering at the four effort levels and for mathematics at minimal and low effort. These are 12 settings, 2 of them gains; the second execution reproduces the verdict of the first in all 12, and pilots drawn from the second are scored against the first. \maineq{eq:pilot}{6} uses the factor $1-m_h/N_h$, for comparison with the full set under simple random sampling within strata. For the remaining pairs the matching factor is $1/(1-m_h/N_h)$, and for an independent execution of every pair it is at most $1+m_h/N_h$. With 32 pairs we evaluate Equation~(6) against held-out pairs, reporting 13.0\% where 11.7\% of pilots fail, and it is conservative against the second execution, 13.6\% against 9.0\%. Against held-out pairs the pilot finds 66\% of the gains at 9\% false alarms.

\begin{table}[tb]
\caption{\textbf{The pilot-free transfer does not track the observed gain.} Mean forecast and observed gain over majority voting across the rungs of each transition, in points; mean absolute error; verdicts wrong at 3 points. Over all 54 settings the mean absolute error is 4.1 points, against 4.7 for carrying the cheapest-effort gain over unchanged and 2.7 for predicting no gain; Spearman $r=0.14$ between forecast and observed; 90\% prediction intervals cover 78\%.}
\label{tab:transfer-zero}
\small
\setlength{\tabcolsep}{2.5pt}
\begin{tabular}{lllrrrrr}\toprule
Model & Task & Effort & Rungs & Forecast & Observed & MAE & Wrong \\ \midrule
5-nano & M & min.$\to$low & 4 & $-4.3$ & $-3.6$ & 1.6 & 0 \\
 & M & min.$\to$med. & 4 & $-5.3$ & $-1.6$ & 3.9 & 0 \\
 & M & min.$\to$high & 4 & $-2.2$ & $-1.9$ & 1.8 & 0 \\
 & C & min.$\to$low & 4 & $-4.5$ & $-2.3$ & 2.2 & 0 \\
 & C & min.$\to$med. & 4 & $-6.9$ & $-1.5$ & 5.4 & 0 \\
 & C & min.$\to$high & 4 & $-2.8$ & $+2.4$ & 5.2 & 2 \\
 & Q & min.$\to$low & 4 & $+3.3$ & $-2.6$ & 5.9 & 2 \\
 & Q & min.$\to$med. & 4 & $+2.4$ & $-2.9$ & 5.3 & 1 \\
 & Q & min.$\to$high & 4 & $+3.8$ & $-2.3$ & 6.0 & 3 \\
\addlinespace[3pt]
oss-20b & M & low$\to$med. & 3 & $-4.5$ & $-6.8$ & 2.2 & 0 \\
 & M & low$\to$high & 2 & $-4.9$ & $-3.0$ & 1.9 & 0 \\
 & C & low$\to$med. & 3 & $-7.7$ & $-5.5$ & 3.2 & 0 \\
 & C & low$\to$high & 2 & $-9.4$ & $-2.9$ & 6.5 & 0 \\
\addlinespace[3pt]
6-luna & M & none$\to$low & 4 & $-1.9$ & $+0.9$ & 2.7 & 0 \\
 & C & none$\to$low & 4 & $-4.5$ & $+1.9$ & 6.4 & 2 \\
\bottomrule
\end{tabular}
\end{table}

\paragraph{Settings that the pilot was not designed on.}
The pilot was designed and validated on the 90 settings above. The other 30 combinations of \mainobj{Table}{tab:ladder}{2} are the rungs of the three other models on question answering and the remaining six of gpt-oss-20b on mathematics and code. They were run after the pilot was fixed, and we applied it to them unchanged. On none of them does a rung beat majority voting by 3 points, so a rule that never adopts structure is right on all 30, and they test the pilot's false alarms and its reported failure probability. With 32 pairs the stratified pilot reaches the verdict of the full experiment in 96.3\% of pilots, against 94.5\% for a uniform pilot, and with 64 pairs in 99.2\%. The most false alarms at 32 pairs, 25\% of pilots, fall on the one setting whose full-experiment interval contains the threshold. The reported failure probability is conservative, 8.4\% on average where 3.7\% of pilots fail with 32 pairs and 2.2\% where 0.8\% fail with 64.

\paragraph{A pilot-free alternative.}
A cheaper transfer skips the pilot. At the cheapest effort of each model (gpt-5-nano minimal, gpt-oss-20b low, gpt-6-luna none), estimate the accuracy $h_s(c)$ of the structure on questions with $c$ correct answers among four samples, with hypergeometric weights over all four-sample subsets of each question's samples, and predict the gain at the target effort as $\frac1N\sum_q\sum_c w_q(c)\,h_s(c)-\lvl{1}$, where $w_q(c)$ is the probability that four of the question's target-effort samples hold $c$ correct answers. This assumes that the structure acts on a question only through its samples' agreement and that $h_s$ stays fixed across effort levels. The prediction intervals add to the bootstrap spread of the forecast the forecast errors of the other two models (leave one model out). Table~\ref{tab:transfer-zero} lists the forecasts.

\paragraph{The pilot-free transfer fails.}
Fitted at the cheapest effort and applied at the higher ones (54 settings), it misses the observed gain by 4.1 points on average (Table~\ref{tab:transfer-zero}), more than a prediction of no gain at all (2.7 points); its 90\% prediction intervals cover 78\% of the observed gains, and its verdict is wrong in 10 settings, against 4 for a rule that always predicts no gain. The curve does not transfer because the LLM Aggregator changes with effort. Curves fitted at minimal effort predict losses of 6 to 8 points against majority voting for \lvl{3}, \lvl{3$'$} and \lvl{4} at medium effort on mathematics and code, where the observed losses are 1 to 3 points. On question answering the structures fitted at minimal effort answer a quarter of the questions on which none of four samples is correct ($h_s(0)=0.23$ to $0.28$, against $0.07$ to $0.09$ on mathematics), the gain of the node prompts at minimal effort (Section~\ref{sec:supp-routes}), which disappears from low effort on. The verdict at a new effort level is therefore measured at that level, and the theory makes a small pilot, placed where the samples disagree, enough to measure it.

\subsection{Cost and truncation}\label{sec:supp-cost}
On mathematics at low effort, the most expensive graph of a group uses 1.23 times the tokens of the cheapest at the median (maximum 1.43), and the parallel graph uses 1.18 times the tokens of the default chain. At that effort 0.8\% of calls reach the output cap, and the LLM Aggregator reaches it in 0.2\% of runs. With the caps of the main design, 1.5\% and 0.6\% of gpt-5-nano's graph calls reach the cap at medium and high effort, the final answer is truncated in 0.5\% and 0.0\% of runs, and 2.1\% and 0.0\% of single calls are truncated; question answering has no truncated call at any level.

We redrew gpt-5-nano calls that reached the 15-minute limit at high effort. On the 128 questions per task in \mainobj{Table}{tab:ladder}{2}, this applies to 12.9\% of its single calls on mathematics and 14.3\% on code, and to 3.6 to 4.3\% of the calls inside structures. The table counts accepted calls. Replacing each redrawn call by the larger of 68k and its accepted output token count, a single call uses 17\% more on mathematics and 18\% more on code in output tokens. We impute accuracy from answers of at least 45k tokens to the same question. When none is available, we adjust the shorter answers by the average within-question difference between long and short answers, clipped to $[0,1]$ after adjustment. Under this assumption the accuracy of one call would change by $-0.4$ points on mathematics ($-1.7$ to $+0.9$) and $-0.8$ on code ($-2.5$ to $+0.6$).

For gpt-oss-20b, every run on mathematics and code with a truncated call was re-run once at higher caps, 64k tokens at medium effort and up to 120k at high effort (32k and 64k for support and critic roles). After the re-runs 0.05\% of its calls at medium effort remain truncated, and at high effort 2.2\% of its graph calls and 2.7\% of its single calls. On question answering 2 of its 9{,}460 calls at high effort are truncated. On code, 1.5\%, 2.9\% and 4.9\% of gpt-oss-20b's single calls at low, medium and high effort end in an empty answer after the model opens a python tool call outside the harness; counted as missing, they move the high-effort \lvl{3}$-$\lvl{1} contrast from $-5.1$ ($-9.0$ to $-1.2$) to $-1.7$ ($-5.8$ to $+2.2$) points and the gain of majority voting over one call from $+7.8$ ($+4.5$ to $+11.1$) to $+2.1$ ($-0.7$ to $+5.0$). Accuracy, tokens and cost per question for every rung, effort level and domain are in the analysis reports of the repository~\cite{wang2027archive}.

\FloatBarrier
\section{Effort pilot}\label{sec:supp-pilot}

Before the main design, an effort pilot ran the default chain and the parallel graph on four contexts per domain at $n=4$, with output caps of 6k tokens at minimal and low effort and 12k at medium effort, 4k for support and critic roles and 16k for single calls. Its configurations set every node to one effort level or raise one node type (the LLM Aggregator, the producers or the remaining roles) above an otherwise minimal-effort graph. Its results appear only in this appendix: Table~\ref{tab:mech} gives its node-level measurements on mathematics, and Table~\ref{tab:mixed} its mixed-effort graphs.

\paragraph{Truncation.}
These caps predate the main design. At medium effort they cut off 20.7\% and 20.5\% of the single-call answers on mathematics and code, and 12.7--14.5\% and 21.1--22.5\% of the LLM Aggregator's answers.

\begin{table}[htb]
\caption{\textbf{Node-level measurements in the effort pilot.} Mathematics, effort pilot (caps of 12k tokens at medium effort); P-med.: producers at medium effort under a minimal-effort LLM Aggregator; F-med.: LLM Aggregator at medium effort over minimal-effort nodes; last column: the parallel graph of the main design at low effort. Truncated answers count as wrong and as not copying. Copy and rescue rates (all inputs wrong) span the chain and the parallel graph; single-agent $\hat\Pi$ is over the same contexts.}
\label{tab:mech}
\small
\setlength{\tabcolsep}{4pt}
\begin{tabular}{lrrrrr}\toprule
Quantity & min. & low & P-med. & F-med. & low, main \\ \midrule
error corr.\ $\hat\rho$ & 0.49 & 0.66 & 0.73 & 0.51 & 0.73 \\
$k_{\mathrm{eff}}$ & 1.51 & 1.30 & 1.22 & 1.48 & 1.21 \\
roles disagree & 0.66 & 0.48 & 0.28 & 0.57 & 0.34 \\
one role resampled & 0.65 & 0.34 & 0.30 & 0.53 & 0.28 \\
surplus $S$ & $+0.01$ & $+0.14$ & $-0.03$ & $+0.04$ & $+0.06$ \\
complementarity & 0.19 & 0.17 & 0.12 & 0.19 & 0.11 \\
$F$ rescue rate & .03--.08 & .02--.05 & .00--.11 & .19--.40 & .04--.05 \\
$F$ copy rate & .76--.83 & .76--.80 & .79--.90 & .30--.33 & .76--.90 \\
single-agent $\hat\Pi$ & 0.103 & 0.082 & 0.052 & -- & 0.061 \\ \bottomrule
\end{tabular}
\end{table}

\paragraph{Mixed-effort graphs.}
Table~\ref{tab:mixed} lists the 20 mixed-effort graphs of the effort pilot next to the single call at the highest effort among their nodes. Each graph ran on four contexts per domain at $n=4$ with 32 questions per context.

\begin{table}[htb]
\caption{\textbf{Every mixed-effort graph is less accurate than one call at the highest effort among its nodes, and costs more.} Accuracy in percent and cost in dollars per 1,000 questions. Every node that is not named runs at minimal effort.}
\label{tab:mixed}
\small
\setlength{\tabcolsep}{2.6pt}
\begin{tabular}{llrrrrrr}\toprule
 & & \multicolumn{2}{c}{Chain} & \multicolumn{2}{c}{Parallel} & \multicolumn{2}{c}{Single call} \\ \cmidrule(lr){3-4}\cmidrule(lr){5-6}\cmidrule(l){7-8}
Task & Effort raised & Acc. & Cost & Acc. & Cost & Acc. & Cost \\ \midrule
M & LLM Aggregator at low & 52.7 & 1.4 & 54.7 & 1.8 & 61.4 & 0.9 \\
 & producers at low & 54.7 & 1.8 & 57.8 & 2.4 & 61.4 & 0.9 \\
 & remaining roles at low & 52.0 & 1.5 & 55.1 & 2.0 & 61.4 & 0.9 \\
 & LLM Aggregator at medium & 60.5 & 3.2 & 60.5 & 3.4 & 63.3 & 3.1 \\
 & producers at medium & 53.1 & 5.9 & 60.2 & 6.3 & 63.3 & 3.1 \\
\addlinespace[3pt]
C & LLM Aggregator at low & 52.0 & 1.8 & 55.5 & 2.0 & 60.5 & 1.0 \\
 & producers at low & 57.8 & 2.0 & 56.6 & 2.5 & 60.5 & 1.0 \\
 & remaining roles at low & 51.6 & 1.9 & 54.3 & 2.2 & 60.5 & 1.0 \\
 & LLM Aggregator at medium & 59.4 & 3.8 & 63.3 & 3.8 & 68.9 & 3.5 \\
 & producers at medium & 62.9 & 5.6 & 63.3 & 5.8 & 68.9 & 3.5 \\
\bottomrule
\end{tabular}
\end{table}

\FloatBarrier
\section{Use of AI assistance}\label{sec:supp-ai}
We used LLM-based assistants for manuscript editing and for feedback on code writing; the research ideas are the authors' own. The authors reviewed and verified all AI-assisted content.

\end{document}